\documentclass[12pt,a4paper]{article}
\usepackage[truedimen,margin=30mm]{geometry}
\usepackage{amsmath,amssymb,amsthm}
\usepackage{graphicx}
\usepackage{booktabs,caption}
\usepackage{natbib}
\usepackage{setspace}
\usepackage{times}
\usepackage[protrusion=false,stretch=25,shrink=25]{microtype}
\usepackage{titlesec}
\usepackage{mathrsfs}

\titleformat*{\section}{\large\bfseries}
\titleformat*{\subsection}{\itshape}
\newtheorem{thm}{Theorem}

\newtheorem{prp}{Proposition}

\newcommand{\papertitle}{Bayesian Regression with Interactions via Shared Ordered Factor Shrinkage}
\title{\bfseries\papertitle\thanks{\today}}
\author{Shinji Tsukamoto$^{1}$ and Shonosuke Sugasawa$^{2}$\\[10pt]
  \normalsize $^{1}$Graduate School of Economics, Keio University\\[2pt]
  \normalsize $^{2}$Faculty of Economics, Keio University}
\date{}

\begin{document}

\maketitle
\onehalfspacing

\begin{center}
{\large\bfseries Abstract}
\end{center}
\noindent
Pairwise interactions among many correlated predictors can be modeled parsimoniously through quadratic regression on latent factors. However, predictive performance depends on appropriate regularization of both the latent factor dimension and the regression structure within the latent factor space. In this paper, we develop a Bayesian factor regression model with interactions by extending the shrinkage mechanism of the multiplicative gamma process (MGP) prior to jointly regularize the factor loading matrix, the linear regression coefficients, and the interaction coefficient matrix. We refer to this model as Triple-block Ordered Shrinkage Regression with Interactions (TORI). To further accommodate sparsity within each parameter block, we propose a novel prior that combines the ordered shrinkage of the MGP with the global-local shrinkage of the horseshoe prior, leading to a sparse extension of TORI (S-TORI). The resulting framework enables simultaneous regularization of the effective factor dimension and individual coefficients within the latent factor space. We investigate the theoretical properties of the proposed prior and derive a posterior sampling scheme based on the Metropolis-within-Gibbs algorithm. Through simulation studies, we examine the predictive performance of the proposed methods under varying latent factor structures. Applications to three real-world datasets illustrate the practical utility of the proposed framework.


\clearpage
\doublespacing

%----------------------------------------------%
%               Introduction                   %
%----------------------------------------------%
\section{Introduction}
\label{sec:introduction}

In many regression problems, the association between a predictor and the response may depend on the values of other predictors.
Regression models incorporating such interactions have been widely used in various fields, including quantitative genetics \citep{forsberg2017accounting}, environmental epidemiology \citep{ferrari2020identifying}, and metabolomics \citep{colicino2021metabolome}.
However, modeling interactions becomes increasingly challenging as the number of predictors grows.
Even when restricted to pairwise interactions, a model with $p$ predictors involves $p(p-1)/2$ potential interaction terms.
The estimation of these interactions is further complicated by strong correlations among predictors.

One way to accommodate interactions is to use flexible regression methods such as Dirichlet additive regression trees \citep[DART;][]{linero2018bayesian}.
However, this approach does not explicitly exploit the dependence structure among predictors.
A natural alternative is to use factor models, which represent the dependence among a large number of predictors through a small number of latent factors \citep{stock2002forecasting,carvalho2008high}.
Building on the framework of factor regression \citep{west2003bayesian}, \citet{ferrari2021fin} proposed factor analysis for interactions (FIN), which models the response as a quadratic function of $K$ latent factors, including both their squares and pairwise products.
For $K < p$, this formulation reduces the number of distinct quadratic coefficients from $p(p+1)/2$ to $K(K+1)/2$ and induces a quadratic coefficient matrix of rank at most $K$ in the original predictor space.
The effectiveness of this dimension reduction for prediction, however, depends critically on the choice of $K$.
As a practical guideline, \citet{ferrari2021fin} recommend setting $K$ to the smallest number of principal components that explain more than 90\% of the total variance in the standardized predictors.
This criterion may yield too few factors, as directions explaining little predictor variation can still be highly informative about the response \citep{jolliffe1982note,hahn2013partial}.
Allowing for more factors can alleviate this concern, but adding the $h$th factor introduces $p$ additional loadings, one linear coefficient, and $h$ quadratic coefficients.
FIN assigns a Dirichlet--Laplace prior \citep{bhattacharya2015dirichlet} to each row of the loading matrix and independent Gaussian priors to the regression coefficients.
These priors provide no common mechanism for shrinking the loadings and regression coefficients associated with a given factor.
This motivates a prior that jointly regularizes these parameters while allowing individual coefficients to remain large.

We propose Triple-block Ordered Shrinkage Regression with Interactions (TORI), an extension of FIN to infinitely many latent factors.
Building on the multiplicative gamma process (MGP) prior \citep{bhattacharya2011sparse}, we assign a common cumulative precision $\tau_h$ to the loadings of factor $h$, its linear coefficient $\omega_h$, and the quadratic coefficients $\Omega_{sh}$ for $s \leq h$.
All three parameter blocks thus inform the degree of shrinkage at each factor level.
For computation, we truncate the model at a sufficiently large $K$, allowing the prior to shrink the contributions of redundant factors.
Our sparse extension (S-TORI) preserves this ordering and introduces a horseshoe hierarchy \citep{carvalho2009handling,carvalho2010horseshoe} within each block.
A global scale for each block and a local scale for each coefficient allow a few large signals to coexist with many small ones.
Under suitable conditions, we show that both infinite models are well defined, bound the error from finite truncation, and establish posterior consistency for the observed distribution and the induced regression function.
We also define a rotation-invariant measure of effective factor dimension from the eigenvalues of a joint Gram matrix constructed from all three blocks.
Our simulation studies show that the predictive advantage of TORI and S-TORI over DART becomes more pronounced as the factor structure strengthens.
The additional benefit of horseshoe shrinkage in S-TORI is particularly evident when each factor loads on only a few predictors.
Applications to three real-world datasets further illustrate the predictive performance of the proposed methods and provide insights into the benefits of horseshoe shrinkage and the sensitivity to the truncation level.

Our work relates to several developments in Bayesian factor modeling.
Extensions of the observation model accommodate ordinal and continuous measurements \citep{quinn2004bayesian}, separate marginal distributions from dependence through Gaussian copulas \citep{murray2013copula}, and allow nonlinear relationships between latent factors and observed variables \citep{zhang2026nonlinear}.
A separate line of work addresses uncertainty about factor dimension through cumulative shrinkage \citep{legramanti2020cumulative} or posterior inference on the number of common factors in sparse loading matrices \citep{fruhwirth2025sparse}.
For prediction, a further question is how to account for the contribution of each factor to the response.
In a joint linear factor model with MGP shrinkage, \citet{palmer2025targeted} use a targeted empirical Bayes procedure to select the residual variance of the response by cross-validation.
This choice gives predictive performance a direct role in factor estimation.
In their low-rank longitudinal factor regression (LowFR) model, \citet{palmer2025lowrank} use MGP priors to shrink successive terms in low-rank decompositions of the linear and quadratic regression coefficients across factors and time.
In TORI and S-TORI, the MGP is indexed by the latent factors themselves.
Each factor's cumulative precision ties the shrinkage of its loadings to that of its linear and squared terms and its interactions with all preceding factors.

The remainder of the paper is organized as follows.
Section~2 presents the proposed models, their theoretical properties, and posterior computation.
Sections~3 and~4 report the simulation studies and real data applications, respectively.
Section~5 discusses the findings and directions for future research.

%----------------------------------------%
%              Method                    %
%----------------------------------------%
\section{Bayesian Regression with Interactinons via Ordered Shrinkage}
\label{sec:method}

\subsection{Settings and models}
\label{subsec:model}

Suppose that we observe independent pairs $Z_i=(X_i,Y_i)$ for $i=1,\ldots,n$, where $X_i=(X_{i1},\ldots,X_{ip})^\top\in\mathbb{R}^p$ is a vector of predictors and $Y_i\in\mathbb{R}$ is the response.
We denote their realizations by $x_i$ and $y_i$, respectively.
To accommodate nonlinear effects and interactions among potentially correlated predictors, we consider the factor analysis for interactions (FIN) model proposed by \citet{ferrari2021fin}, given by
\begin{equation}
Y_i= \eta_i^\top \omega + \eta_i^\top \Omega \eta_i + \varepsilon_{y,i},
\qquad
X_i= \Lambda \eta_i + \varepsilon_{x,i},
\label{eq:fin_model}
\end{equation}
where $\eta_i \sim N_K(0,I_K)$ is a vector of latent factors, $\Lambda \in \mathbb{R}^{p \times K}$ is a factor loading matrix, $\omega \in \mathbb{R}^K$ is a vector of linear regression coefficients, and $\Omega \in \mathbb{R}^{K \times K}$ is a symmetric matrix of quadratic regression coefficients.
Following their model specification, we assume that $\varepsilon_{x,i} \sim N_p(0,\Psi)$ and $\varepsilon_{y,i} \sim N(0,\sigma_y^2)$, where $\Psi = \operatorname{diag} (\sigma_{x,1}^2,\ldots,\sigma_{x,p}^2)$.
The latent factors and the two error terms are assumed to be mutually independent.

An important property of the FIN model is that it induces a quadratic regression function in the original predictor space.
Under model \eqref{eq:fin_model}, the conditional distribution of $\eta_i$ given $X_i$ is $N_K(AX_i,V)$, where $V = (\Lambda^\top \Psi^{-1}\Lambda + I_K)^{-1}$ and $A = V\Lambda^\top \Psi^{-1}$.
Integrating out the latent factors yields
\begin{equation}
    \mathbb{E}[Y_i \mid X_i]
    = \alpha + X_i^\top \beta + X_i^\top Q X_i,
    \label{eq:induced_regression}
\end{equation}
where $\alpha = \operatorname{tr}(\Omega V)$, $\beta = A^\top \omega$, and $Q = A^\top \Omega A$ (see Proposition 1 of \citealp{ferrari2021fin}).
Hence, the model retains the quadratic regression structure in the original predictor space, allowing us to characterize both main effects and pairwise interactions among the observed predictors.

When $K$ is substantially smaller than $p$, the factor representation provides a parsimonious parameterization of the quadratic regression function.
In particular, the number of distinct quadratic coefficients is reduced from $p(p+1)/2$ in the original predictor space to $K(K+1)/2$ in the latent factor space.
Moreover, the induced quadratic coefficient matrix $Q$ has rank at most $K$.
Although this dimension reduction is an attractive feature of the FIN model, the appropriate number of latent factors is generally unknown in practice.
In Bayesian factor analysis, a widely used approach to accommodating uncertainty about the number of factors is the infinite factor model of \citet{bhattacharya2011sparse}, which employs a multiplicative gamma process (MGP) shrinkage prior to encourage stronger shrinkage of higher-indexed factor loadings.
Building on this approach, we develop an ordered shrinkage framework for quadratic factor regression that jointly regularizes the three parameter blocks $\Lambda$, $\omega$, and $\Omega$.

\subsection{Triple-block ordered shrinkage}
\label{subsec:tori}

To accommodate uncertainty about the number of latent factors, we build upon the multiplicative gamma process (MGP) shrinkage prior proposed by \citet{bhattacharya2011sparse}.
Let $\lambda_{jh}$ denote the $(j,h)$ entry of the factor loading matrix $\Lambda$, for $j=1,\ldots,p$ and $h\geq 1$.
The MGP prior is specified as
\begin{equation}
\begin{aligned}
\lambda_{jh}\mid\varphi_{\lambda,jh},\tau_h
        &\sim N\left(0,\frac{1}{\varphi_{\lambda,jh}\tau_h}\right), \quad
        \varphi_{\lambda,jh}
        \sim \operatorname{Ga}\left(\frac{\nu}{2},\frac{\nu}{2}\right),
        \quad \tau_h=\prod_{\ell=1}^{h}\delta_\ell,\\
        \delta_1
        &\sim \operatorname{Ga}(a_1,1),
        \qquad \delta_\ell\sim\operatorname{Ga}(a_2,1),
        \quad \ell\geq2,
    \end{aligned}
    \label{eq:mgp_prior}
\end{equation}
where $\operatorname{Ga}(a,b)$ denotes the gamma distribution with shape parameter $a$ and rate parameter $b$.
The local precision parameter $\varphi_{\lambda,jh}$ controls the shrinkage of each individual loading, whereas the cumulative precision parameter $\tau_h$ controls the overall shrinkage of the $h$th column of $\Lambda$.
The multiplicative construction of $\tau_h$ encourages stronger shrinkage of higher-indexed columns.
This construction allows for a potentially infinite number of factors while regularizing the effective dimension of the factor model.
Unlike conventional factor analysis, quadratic factor regression involves three parameter blocks associated with the latent factors, namely $\Lambda$, $\omega$, and $\Omega$.
Applying ordered shrinkage only to $\Lambda$ does not directly regularize the contributions of the latent factors to the response.
We therefore extend the MGP shrinkage mechanism to jointly regularize the three parameter blocks through the shared cumulative precision parameters $\tau_h$.

For the linear regression coefficients, we adopt the same shrinkage structure as that used for the factor loadings.
Specifically, we assign $\omega_h\mid\varphi_{\omega,h},\tau_h \sim N\bigl(0,(\varphi_{\omega,h}\tau_h)^{-1}\bigr)$ and $\varphi_{\omega,h}\sim\operatorname{Ga}(\nu/2,\nu/2)$, where $\varphi_{\omega,h}$ controls coefficient-specific shrinkage of $\omega_h$.
The cumulative precision parameter $\tau_h$ is thus shared by the $h$th column of $\Lambda$ and the $h$th entry of $\omega$.

To extend ordered shrinkage to the symmetric quadratic coefficient matrix $\Omega$, we determine the shrinkage level of each entry $\Omega_{st}$ according to the larger of the two factor indices $s$ and $t$.
Let $\Omega_{st}$ denote the $(s,t)$ entry of $\Omega$.
We assign
\begin{equation*}
    \begin{aligned}
        \Omega_{st}
        \mid \varphi_{\Omega,st},\tau_{\max(s,t)}
        &\sim N\left(0,
        \frac{1}{\varphi_{\Omega,st}\tau_{\max(s,t)}}\right), \qquad
        \varphi_{\Omega,st}
        \sim \operatorname{Ga}
        \left(\frac{\nu}{2},\frac{\nu}{2}\right),
    \end{aligned}
\end{equation*}
for $1\leq s\leq t$, with $\Omega_{ts}=\Omega_{st}$.
The local precision parameter $\varphi_{\Omega,st}$ controls coefficient-specific shrinkage.
All entries satisfying $\max(s,t)=h$ share the same cumulative precision parameter $\tau_h$, resulting in an L-shaped shrinkage structure in $\Omega$.
This construction extends the column-wise shrinkage mechanism of the MGP prior to a symmetric coefficient matrix.

The key feature of the proposed prior is that the cumulative precision parameter $\tau_h$ is shared across the three parameter blocks.
Specifically, the factor loadings $\lambda_{1h},\ldots,\lambda_{ph}$, the linear regression coefficient $\omega_h$, and the quadratic regression coefficients $\Omega_{1h},\ldots,\Omega_{hh}$ share the same cumulative precision parameter $\tau_h$.
This construction induces coordinated shrinkage across the three parameter blocks according to a common ordering of the latent factors, thereby jointly regularizing the effective factor dimension and the regression structure in the latent factor space.

All local precision parameters and multiplicative gamma parameters are mutually independent a priori.
Conditional on these parameters, the entries of $\Lambda$, $\omega$, and the upper triangular part of $\Omega$, including its diagonal, are mutually independent.
We refer to the resulting model as Triple-block Ordered Shrinkage Regression with Interactions (TORI).
For the error variances, we assign independent inverse-gamma priors $\sigma_{x,j}^2 \sim \operatorname{IG}(a_x,b_x)$ for $j=1,\ldots,p$ and $\sigma_y^2 \sim \operatorname{IG}(a_y,b_y)$, independently of the remaining prior parameters, where $\operatorname{IG}(a,b)$ denotes the inverse-gamma distribution with shape parameter $a$ and scale parameter $b$.

\subsection{Sparse extension of TORI}
\label{subsec:stori}

Although TORI provides both factor-level and coefficient-specific shrinkage, greater prior concentration around zero may be desirable when the underlying parameter structure is sparse.
We then develop a sparse extension of TORI while retaining its shared ordered shrinkage structure.
Sparse factor models have been widely studied as a means of characterizing dependence structures among high-dimensional variables \citep{carvalho2008high,bhattacharya2011sparse}.
In the context of quadratic factor regression, sparsity may arise not only in the factor loading matrix but also in the linear and quadratic regression coefficients.
For example, each observed predictor may depend on only a subset of the latent factors, and only a small number of latent factors and their interactions may be relevant to the response.
Although TORI incorporates element-specific shrinkage through gamma-distributed local precision parameters, it is desirable to introduce a shrinkage mechanism that more strongly favors coefficients near zero while accommodating large signals.

To this end, we build upon the horseshoe (HS) prior \citep{carvalho2010horseshoe}.
For a generic regression coefficient $\vartheta$, the horseshoe prior can be represented hierarchically as $\vartheta \mid \phi,S \sim N(0,\phi^2 S^2)$, with independent priors $S \sim C^+(0,1)$ and $\phi \sim C^+(0,1)$, where $C^+(0,1)$ denotes the standard half-Cauchy distribution.
When this hierarchy is applied to a collection of coefficients, the global scale parameter $\phi$ controls the overall degree of shrinkage, whereas the local scale parameter $S$ allows each coefficient to adapt individually.
Conditional on a positive global scale, the marginal prior density obtained by integrating out the local scale has a singularity at zero and heavy tails, allowing strong shrinkage of small coefficients while accommodating large signals.
The conventional horseshoe prior, however, does not explicitly account for the ordering of latent factors.

To incorporate factor-specific regularization into the horseshoe hierarchy, we introduce the cumulative precision parameter $\tau_h$ defined in \eqref{eq:mgp_prior}.
For each coefficient at level $h$, we divide its conditional prior variance by $\tau_h$.
This construction combines the global-local shrinkage mechanism of the horseshoe prior with the ordered shrinkage mechanism of the MGP prior, encouraging stronger shrinkage of coefficients associated with higher-indexed factors.
Specifically, we replace the gamma-distributed local precision parameters in TORI with horseshoe-type global-local scale parameters while retaining the shared cumulative precision parameters.
Following the triple-block shrinkage structure introduced in Section~\ref{subsec:tori}, we assign $\lambda_{jh} \mid \phi_\lambda,S_{\lambda,jh},\tau_h \sim N(0,\phi_\lambda^2 S_{\lambda,jh}^2/\tau_h)$ and $\omega_h \mid \phi_\omega,S_{\omega,h},\tau_h \sim N(0,\phi_\omega^2 S_{\omega,h}^2/\tau_h)$ for $j=1,\ldots,p$ and $h\geq 1$.
For the quadratic regression coefficients, we assign $\Omega_{st} \mid \phi_\Omega,S_{\Omega,st},\tau_{\max(s,t)} \sim N(0,\phi_\Omega^2 S_{\Omega,st}^2/\tau_{\max(s,t)})$ for $1\leq s\leq t$, with $\Omega_{ts}=\Omega_{st}$.
The block-specific global scale parameters $\phi_\lambda$, $\phi_\omega$, and $\phi_\Omega$ and the element-specific local scale parameters $S_{\lambda,jh}$, $S_{\omega,h}$, and $S_{\Omega,st}$ are assigned mutually independent standard half-Cauchy priors $C^+(0,1)$.
These scale parameters are independent of the multiplicative gamma parameters.
Conditional on the scale and precision parameters, all distinct coefficients in the three parameter blocks are mutually independent.
The prior distributions of the shared cumulative precisions $\tau_h$ and the error variances remain unchanged from those in TORI.

The proposed prior provides three levels of shrinkage.
The global scales control the overall degree of shrinkage within each parameter block, whereas the local scales allow coefficient-specific adaptation.
The shared cumulative precision parameters induce coordinated shrinkage across the three blocks according to the ordering of the latent factors, preserving the L-shaped shrinkage structure of TORI in $\Omega$.
By combining block-specific global scales with shared cumulative precision parameters, the proposed prior accommodates differences in sparsity across the three parameter blocks while maintaining a common ordering of the latent factors.
We refer to the resulting model as sparse TORI (S-TORI).
In the following subsection, we examine the marginal prior properties of TORI and S-TORI to clarify their differences in shrinkage behavior.

\subsection{Theoretical properties}
\label{sec:stori:theory}

TORI and S-TORI differ in how they shrink individual coefficients but impose the same prior on the cumulative precisions $\{\tau_h\}_{h\geq 1}$.
We first examine the marginal density of a coefficient under S-TORI.
For both priors, we establish the existence of the infinite model, bound the error from finite truncation, and prove posterior consistency for the observed distribution and the induced regression function.
The proofs of all results in this section are provided in the Supplementary Material. 

Let \(a\) index a free coefficient \(\vartheta_a\) in \(\Lambda\), \(\omega\), or the upper triangle of \(\Omega\), including its diagonal.
Write \(b(a)\in\{\lambda,\omega,\Omega\}\) for its block.
Its level \(h(a)\) is \(h\) for \(\lambda_{jh}\) and \(\omega_h\), and \(\max(s,t)\) for \(\Omega_{st}\).
Under either prior, \(\vartheta_a=\tau_{h(a)}^{-1/2}U_aN_a\), where \(N_a\) is standard normal.
For TORI, \(U_a=\varphi_a^{-1/2}\) with local precision \(\varphi_a\sim\mathrm{Ga}(\nu/2,\nu/2)\).
For S-TORI, \(U_a=\phi_{b(a)} S_a\), the product of the global scale for block \(b(a)\) and the local scale for coefficient \(a\).
We first establish the following shrinkage property of S-TORI. 

% Proposition
\begin{prp}[Marginal shrinkage under S-TORI]\label{stori:p:density}
Suppose that \(\vartheta_a\) follows the S-TORI prior, with \(U_a=\phi_{b(a)}S_a\), where \(\phi_{b(a)}\) and \(S_a\) are independent standard half-Cauchy random variables.
At any fixed level \(h=h(a)\), the marginal density \(f_h\) of \(\vartheta_a\) satisfies \(f_h(x)\sim c_{0h}\log^2(1/|x|)\) as \(x\to0\).
If all gamma increments through level \(h\) have shape greater than \(1/2\), then \(f_h(x)\sim c_{\infty h}\log|x|/|x|^2\) as \(|x|\to\infty\), where both constants are positive.
\end{prp}

For fixed \(\tau_h\) and \(\phi_{b(a)}\), integrating out the local scale gives a density with a logarithmic singularity at zero.
Integrating over \(\phi_{b(a)}\) introduces a second logarithmic factor.
Proposition~\ref{stori:p:density} shows that incorporating the ordered shrinkage structure of the MGP preserves the asymptotic behavior of the fully marginalized horseshoe density both near zero and in the tails under the stated conditions.
Thus, S-TORI combines ordered shrinkage across factor levels with horseshoe-type global-local shrinkage within each parameter block, accommodating many small coefficients alongside a few large ones.

To study shrinkage across levels, suppose there exists \(q\) such that
\begin{equation}
0<q<\min\{1,2a_1,2a_2\},\qquad
 r=\frac{\Gamma(a_2-q/2)}{\Gamma(a_2)}<1 .
 \label{stori:eq:S}
\end{equation}
For TORI, choose \(q<\nu\) as well.
Whenever \eqref{stori:eq:S} holds, this can be achieved by decreasing \(q\).
Throughout, \(p\) is fixed, the loadings are unrestricted, and all prior hyperparameters are positive.
Write \(\Theta=(\Lambda,\omega,\Omega,\Psi,\sigma_y^2)\) for the model parameters.
For \(J\in\{K,\infty\}\), let \(\Pi_J\) denote either prior with \(J\) factors and \(P_\Theta\) the law of \((X,Y)\) after integrating out the factors.

% Proposition
\begin{prp}[Absolute summability and finite truncation]
\label{stori:p:decay}
Fix \(q\) satisfying \eqref{stori:eq:S}, with \(q<\nu\) for TORI.
Under either prior, there is a prior-specific constant \(M_q\in(0,\infty)\) such that \(\mathbb{E}[|\vartheta_a|^q]=M_qr^{h(a)-1}\) for every free coefficient \(\vartheta_a\).
Consequently, the coefficients in all three parameter blocks are absolutely summable almost surely, that is,
\[
\sum_{j=1}^{p}\sum_{h=1}^{\infty}|\lambda_{jh}|
+\sum_{h=1}^{\infty}|\omega_h|
+\sum_{s=1}^{\infty}\sum_{t=1}^{\infty}|\Omega_{st}|
<\infty
\quad\text{almost surely}.
\]
Hence, the infinite factor model is well defined.
Moreover, let \(\Theta^{[K]}\) retain the first \(K\) levels, including the leading \(K\times K\) block of \(\Omega\), with noise variances unchanged.
For any \(r<\rho<1\) and \(\epsilon>0\), it holds that 
\[
\Pi_\infty\left\{
W_2(P_\Theta,P_{\Theta^{[K]}})>\epsilon
\right\}
\leq C_\rho\epsilon^{-q}\rho^K,
\]
where \(W_2\) is the quadratic Wasserstein distance and \(C_\rho\) is independent of \(K\) and \(\epsilon\).
\end{prp}

Proposition~\ref{stori:p:decay} extends the well-definedness and geometric truncation guarantees of \cite{bhattacharya2011sparse} to quadratic factor regression under both TORI and S-TORI.
By working with fractional moments, we establish absolute summability across all three parameter blocks and control the truncation error in the joint distribution of the predictors and response, even under the heavy-tailed horseshoe hierarchy.
For a common \(q\) and common gamma hyperparameters, the distribution of \(U_a\) changes \(M_q\) but leaves the decay factor \(r\) unchanged.
This geometric decay offsets the linear growth in the number of quadratic coefficients at each level.
The bound controls the prior probability of an approximation error in the sampling distribution.
It does not compare fitted posteriors at different truncation levels.

Let \(\mathcal T_K\) consist of the parameters with \(K\) factors, symmetric \(\Omega\), and positive noise variances.
Define \(\mathcal T_\infty\) analogously for infinitely many factors, requiring absolute summability of the three coefficient blocks.
A finite-factor truth belongs to \(\mathcal T_\infty\) by zero padding.
Write \(m_\Theta(x)=\alpha+x^\top\beta+x^\top Qx\) for the conditional mean of \(Y\) given \(X=x\).
The following theorem establishes posterior consistency of the proposed models. 

% Theorem
\begin{thm}[Posterior consistency]\label{stori:t:weak}
Suppose \(Z_i=(X_i,Y_i)\) are i.i.d.\ from \(P_0=P_{\Theta_0}\) for some \(\Theta_0\in\mathcal T_J\), and the prior is fixed independently of the data and sample size.
Assume \eqref{stori:eq:S} if \(J=\infty\).
No such condition is needed if \(J=K\) is fixed in advance.
Under either TORI or S-TORI, for every weakly open neighborhood \(U\) of \(P_0\), it holds that $\Pi_J(P_\Theta\notin U\mid Z_{1:n})\rightarrow 0$ $(P_0^\infty\text{-almost surely})$.
The posterior also concentrates almost surely on every Euclidean neighborhood of \((\alpha_0,\beta_0,Q_0)\) and every \(L^2(P_{0,X})\) neighborhood of \(m_{\Theta_0}\), where \(P_{0,X}\) is the true marginal law of \(X\).
\end{thm}

The proof establishes Kullback--Leibler support for both priors and applies the posterior consistency theorem of \citet{schwartz1965bayes}.
The Gaussian quadratic structure then allows recovery of the main effects and pairwise interactions from observable moments without identifying the latent coordinates.

\subsection{Posterior computation}
\label{subsec:computation}

For posterior computation, we approximate the infinite factor representation by retaining the first $K$ latent factors, where $K$ is chosen to be sufficiently large to accommodate potentially relevant factors.
The effective factor dimension is regularized through the ordered shrinkage prior within this truncated representation.
The specific choices of $K$ are described in the subsequent numerical studies.

Given the observed data $\mathcal{D}_n=\{(X_i,Y_i)\}_{i=1}^n$, posterior inference for both TORI and S-TORI is conducted using a Markov chain Monte Carlo (MCMC) algorithm based on a Metropolis-within-Gibbs sampler.
Conditional on the latent factors and shrinkage parameters, the factor loadings and regression coefficients admit Gaussian full conditional distributions, allowing efficient block updates.
The error variances are updated from their inverse-gamma full conditional distributions.
Owing to the quadratic term in the response model, the full conditional distribution of each latent factor vector $\eta_i$ is generally non-Gaussian.
Following \citet{ferrari2021fin}, we therefore update the latent factors using the Metropolis-adjusted Langevin algorithm
(MALA, \citealp{roberts1996exponential}).

Under TORI, the local precision parameters admit conjugate gamma updates.
Under S-TORI, we exploit the inverse-gamma representation of the half-Cauchy distribution \citep{makalic2016simple} to facilitate Gibbs updates of the global and local scale parameters.
For both models, the multiplicative gamma parameters are updated from their gamma full conditional distributions using information from all three parameter blocks.
We describe one iteration of the resulting
Metropolis-within-Gibbs sampler below.
Additional details are provided in
Section~\ref{app:tori:computation} of the
Supplementary Material.

Using the notation introduced in
Section~\ref{sec:stori:theory},
let $\mathcal I_h=\{a:h(a)=h\}$ denote the index set
of the free coefficients associated with factor
level $h$.
The conditional prior precision of each coefficient
$\vartheta_a$ is given by
\[
d_a=\frac{\tau_{h(a)}}{U_a^2}
=
\begin{cases}
\tau_{h(a)}\varphi_a,
& \text{TORI},\\[4pt]
\tau_{h(a)}/(\phi_{b(a)}^2S_a^2),
& \text{S-TORI}.
\end{cases}
\]
Let $P_\omega$, $P_\Omega$, and $P_{\lambda,j}$
denote the diagonal matrices of these prior precisions
for $\omega$, the distinct entries of $\Omega$,
and the $j$th row of $\Lambda$, respectively.
Let $\lambda_j^\top$ denote the $j$th row
of $\Lambda$.
Each update below uses the most recent values of
all other variables, and a dash in the conditioning
set denotes conditioning on all remaining variables.

\medskip
\noindent
\emph{Step 1. Update the factor loadings and regression coefficients.}
Let $X$ denote the $n\times p$ matrix with rows $X_i^\top$, and let $Y=(Y_1,\ldots,Y_n)^\top$.
Let $E$ denote the $n\times K$ matrix with rows $\eta_i^\top$, and let $z=\operatorname{vech}_u(\Omega)$ collect the upper triangular entries of $\Omega$, including its diagonal.
Define $W$ in the same order as $z$ by $W_{i,(s,s)}=\eta_{is}^2$ and $W_{i,(s,t)}=2\eta_{is}\eta_{it}$ for $s<t$, so that $(Wz)_i=\eta_i^\top\Omega\eta_i$.
Draw the linear and quadratic regression coefficients successively from
\begin{align*}
\omega\mid - &\sim N_K\left(Q_\omega^{-1}\frac{E^\top(Y-Wz)}{\sigma_y^2},\ Q_\omega^{-1}\right),\\
z\mid - &\sim N_{K(K+1)/2}\left(Q_\Omega^{-1}\frac{W^\top(Y-E\omega)}{\sigma_y^2},\ Q_\Omega^{-1}\right),
\end{align*}
where
\[
Q_\omega=P_\omega+\frac{E^\top E}{\sigma_y^2},
\qquad
Q_\Omega=P_\Omega+\frac{W^\top W}{\sigma_y^2}.
\]
After drawing $z$, set $\Omega_{st}=\Omega_{ts}=z_{(s,t)}$ for $s\leq t$.
For $j=1,\ldots,p$, independently draw
\[
\lambda_j\mid - \sim N_K\left(Q_{\lambda,j}^{-1}\frac{E^\top X_{\cdot j}}{\sigma_{x,j}^2},\ Q_{\lambda,j}^{-1}\right),
\qquad
Q_{\lambda,j}=P_{\lambda,j}+\frac{E^\top E}{\sigma_{x,j}^2},
\]
where $X_{\cdot j}$ denotes the $j$th column of $X$.

\medskip
\noindent
\emph{Step 2. Update the error variances.}
Draw the error variances independently from
\begin{align*}
\sigma_y^2\mid - &\sim \operatorname{IG}\left(a_y+\frac{n}{2},\ b_y+\frac{1}{2}\|Y-E\omega-Wz\|_2^2\right),\\
\sigma_{x,j}^2\mid - &\sim \operatorname{IG}\left(a_x+\frac{n}{2},\ b_x+\frac{1}{2}\|X_{\cdot j}-E\lambda_j\|_2^2\right),
\end{align*}
for $j=1,\ldots,p$.

\medskip
\noindent
\emph{Step 3. Update the latent factors.}
Let $L_i(u)$ denote the log full conditional density of $\eta_i$ evaluated at $u$, up to an additive constant.
For each $i=1,\ldots,n$, generate a MALA proposal
\[
u'\sim N_K\left(u+\frac{\epsilon^2}{2}\nabla L_i(u),\ \epsilon^2 I_K\right),
\qquad u=\eta_i,
\]
where $\epsilon>0$ is the step size.
Accept or reject each proposal independently using the Metropolis--Hastings acceptance probability.
The expressions for $L_i(u)$, its gradient, and the acceptance probability are provided in Section~\ref{app:tori:sampler} of the Supplementary Material.

\medskip
\noindent
\emph{Step 4. Update the prior-specific shrinkage parameters.}
Under TORI, draw each local precision parameter from
\[
\varphi_a\mid - \sim \operatorname{Ga}\left(\frac{\nu+1}{2},\ \frac{\nu+\tau_{h(a)}\vartheta_a^2}{2}\right).
\]
Under S-TORI, update the squared local scales $S_a^2$ and their associated auxiliary variables, followed by the squared block-specific global scales $\phi_b^2$ and their associated auxiliary variables.
The corresponding inverse-gamma full conditional distributions are provided in Section~\ref{app:tori:iteration} of the Supplementary Material.

\medskip
\noindent
\emph{Step 5. Update the shared gamma increments.}
The gamma increment $\delta_t$ enters the conditional prior precision of every coefficient at factor levels $h\geq t$.
Each level $h$ contains $p$ factor loadings, one linear regression coefficient, and $h$ distinct quadratic regression coefficients.
Define
\[
N_t=\sum_{h=t}^{K}(p+h+1),
\qquad
R_t=\sum_{h=t}^{K}\tau_h^{(-t)}\sum_{a\in\mathcal I_h}\frac{\vartheta_a^2}{U_a^2},
\]
where $\tau_h^{(-t)}=\tau_h/\delta_t$ for $h\geq t$.
Under either prior, draw
\[
\delta_t\mid - \sim \operatorname{Ga}\left(\alpha_t+\frac{N_t}{2},\ 1+\frac{R_t}{2}\right),
\qquad
\alpha_t=
\begin{cases}
a_1, & t=1,\\
a_2, & t\geq2.
\end{cases}
\]
Update $\delta_t$ sequentially for $t=1,\ldots,K$, recomputing the affected cumulative precisions after each draw.

\medskip
\noindent
The proposed sampler can readily accommodate missing observations under ignorable missingness and ordinal variables with known thresholds through an additional data augmentation step.
Further details are provided in Section~\ref{app:tori:sampler} of the Supplementary Material.

\subsection{Posterior prediction and effective factor dimension}
\label{subsec:prediction}

Let $\{\Theta^{(m)}\}_{m=1}^M$ denote posterior draws of $\Theta$ obtained from the MCMC algorithm.
For a new observation with $X_\ast=x_\ast$, we construct the predictive distribution as $\widetilde{p}(y_\ast\mid x_\ast,\mathcal{D}_n) =\int p(y_\ast\mid x_\ast,\Theta) \pi(\Theta\mid\mathcal{D}_n)\,d\Theta$, treating $x_\ast$ as given without updating the parameter posterior obtained from the training data.
Using the conditional expectation in \eqref{eq:induced_regression}, we estimate the predictive mean by $\widehat{y}_\ast=M^{-1}\sum_{m=1}^M m_{\Theta^{(m)}}(x_\ast)$, where $m_\Theta(x_\ast)=\mathbb{E}_\Theta[Y_\ast\mid X_\ast=x_\ast]$ is evaluated analytically.
To construct predictive intervals, we generate $\eta_\ast^{(m)}$ from its conditional Gaussian distribution given $X_\ast=x_\ast$ and $\Theta^{(m)}$, as described in Section~\ref{subsec:model}, and subsequently draw $y_\ast^{(m)}$ from the response model conditional on $\eta_\ast^{(m)}$ and $\Theta^{(m)}$.
An equal-tailed $100(1-\gamma)\%$ predictive interval is obtained from the empirical $\gamma/2$ and $1-\gamma/2$ quantiles of $\{y_\ast^{(m)}\}_{m=1}^M$.

Since TORI and S-TORI employ continuous shrinkage priors,
redundant factors are generally associated with small but
nonzero coefficients.
In Bayesian multistudy factor analysis, \citet{devito2021bayesian}
determine the numbers of shared and study-specific factors
from the posterior means of the ordered eigenvalues of the
corresponding covariance components.
Following this approach, \citet{awaya2026tree} use the ordered
eigenvalues of \(\Lambda\Lambda^\top\), averaged over posterior
draws, to assess the effective factor dimension in a tree-embedded
factor model for categorical distributions.
In quadratic factor regression, a factor with small loadings
may still contribute substantially to the response through
linear or quadratic terms.
To account for both the predictor and response models,
we introduce the joint Gram matrix
\begin{equation}
    G_{\mathrm{joint}}
    =
    \frac{\Lambda^\top\Lambda}
    {\operatorname{tr}(\Lambda^\top\Lambda)}
    +
    \frac{\omega\omega^\top}
    {\operatorname{tr}(\omega\omega^\top)}
    +
    \frac{\Omega^\top\Omega}
    {\operatorname{tr}(\Omega^\top\Omega)}.
    \label{eq:joint_gram}
\end{equation}
Each term is set to the zero matrix if its denominator is zero.
Trace normalization assigns equal weight to the three nonzero parameter blocks and prevents differences in their overall magnitudes from dominating the criterion.

Let $\rho_1^{(m)}\geq\cdots\geq\rho_K^{(m)}\geq0$ denote the ordered eigenvalues of $G_{\mathrm{joint}}^{(m)}$ at the $m$th posterior draw, and let $\bar{\rho}_h=M^{-1}\sum_{m=1}^M\rho_h^{(m)}$.
For a prescribed threshold $c\in(0,1)$, we define the effective factor dimension as
\begin{equation}
    K_{\mathrm{eff}}(c)
    =
    \min\left\{
        r\in\{1,\ldots,K\}:
        \frac{\sum_{h=1}^r\bar{\rho}_h}
        {\sum_{h=1}^K\bar{\rho}_h}
        \geq c
    \right\},
    \label{eq:effective_factor_dimension}
\end{equation}
provided that the denominator is positive.
This criterion is invariant to orthogonal rotations of the latent factor representation and incorporates information from all three parameter blocks.
Throughout our numerical studies, we set $c=0.90$ and use $K_{\mathrm{eff}}(c)$ as a posterior diagnostic of dimensionality reduction.
All $K$ factors are retained for posterior prediction.

%----------------------------------------------%
%            Simulation Studies                %
%----------------------------------------------%
\section{Simulation Studies}
\label{sec:simulation}

We conduct two simulation experiments to examine how the predictive performance of TORI and S-TORI depends on the underlying factor structure of the predictors.
Simulation~1 investigates the effect of factor strength, while Simulation~2 examines the effect of loading sparsity.
Comparing TORI and S-TORI under the same ordered shrinkage structure allows us to assess the contribution of horseshoe-type shrinkage.

\subsection{Simulation design}
\label{subsec:sim-design}

Our data-generating process follows the factor scenario in Section~4 of \cite{ferrari2021fin}.
We adopt their dense and sparse settings for the interaction coefficient matrix \(B_0\) and extend the design to vary the factor structure of the predictors.
We generate the response directly from the observed predictors according to
\[
 X_i\sim N_p(0,\Sigma_X), \qquad
 Y_i=X_i^\top\beta_0+X_i^\top B_0 X_i+\epsilon_i,
 \qquad \epsilon_i\sim N(0,1).
\]
Here \(\epsilon_i\) is independent of \(X_i\).
The simulation design specifies a homoscedastic quadratic regression directly in the observed predictors.
It therefore evaluates predictive performance under model misspecification, outside the setting of Theorem~\ref{stori:t:weak}.
We set \(p=50\) and randomly select 25 nonzero main effects.
Following \cite{ferrari2021fin}, we impose strong heredity by allowing an interaction only when both corresponding main effects are nonzero.
From the \(\binom{25}{2}=300\) eligible pairs, we sample 245 pairs in the dense setting and 61 in the sparse setting uniformly without replacement, corresponding to 20\% and approximately 5\% of all \(\binom{50}{2}\) pairs, respectively.
The matrix \(B_0\) is symmetric with zero diagonal.
Each active main effect and each selected upper-triangular entry of \(B_0\) has an independent uniform magnitude on \([0.5,1]\) and either sign with equal probability.
Each selected pair \(j<\ell\) thus contributes \(2(B_0)_{j\ell}X_{ij}X_{i\ell}\) to the response.

For \(p=50\), \citet{ferrari2021fin} use 17 factors and the covariance matrix \(\Lambda_0\Lambda_0^\top+I_p\).
To vary factor strength while keeping total predictor variance fixed, we specify the covariance matrix as
\[
\Sigma_X=\rho_X\,\frac{p\Lambda_0\Lambda_0^\top}{\operatorname{tr}(\Lambda_0\Lambda_0^\top)}+(1-\rho_X)I_p,
 \qquad \Lambda_0\in\mathbb R^{p\times K_0}.
\]
The \(K_0\) common factors account for a fraction \(\rho_X\) of the total variance \(\operatorname{tr}(\Sigma_X)=p\).
We draw independent standard normal loadings, randomly retain a fraction \(d_\Lambda\) of the entries in each column, set the others to zero, and rescale each column to preserve its original Euclidean norm.
For both the dense and sparse settings of \(B_0\), we consider \(K_0\in\{5,10,15\}\).
In Simulation~1, we vary \(\rho_X\in\{0.3,0.5,0.7,0.9\}\) while fixing \(d_\Lambda=1\).
In Simulation~2, we vary \(d_\Lambda\in\{1,0.3,0.1\}\) while fixing \(\rho_X=0.9\).
These loading densities correspond to 50, 15 and 5 nonzero entries per column, respectively.
The two experiments share the setting \((\rho_X,d_\Lambda)=(0.9,1)\) for each \(K_0\), giving 18 distinct settings per interaction density.
We leave the response coefficients on their original scale.

For each simulated dataset, we apply the two proposed methods (TORI and S-TORI) together with two competitors, FIN \citep{ferrari2021fin} and Dirichlet additive regression trees (DART, \citealp{linero2018bayesian}).
For TORI and S-TORI, we set \(K=20\), \(a_1=2\), and \(a_2=3\).
We additionally set \(\nu=3\) for TORI.
For both methods, we assign independent \(\operatorname{IG}(2,1)\) priors to the predictor and response error variances.
For FIN, we assign a Dirichlet--Laplace (DL) prior to each row of the loading matrix and independent \(\operatorname{IG}(0.5,0.5)\) priors to the predictor and response error variances.
We select the smallest number of factors for which the cumulative proportion of the singular values of the training predictor correlation matrix reaches at least 90\%, subject to an upper bound of 20.
Our threshold differs from the strict inequality used by \citet{ferrari2021fin} only when the cumulative proportion is exactly 90\%.
Since the DL prior encourages element-wise sparsity in the loading matrix, FIN provides a particularly relevant benchmark in Simulation~2, especially when \(d_\Lambda\) is small.

For TORI, S-TORI and FIN, we run 5,000 MCMC iterations and retain the final 1,000 without thinning.
We initialize the MALA step size at 0.05 and adapt it during the first 2,000 iterations to target an acceptance rate of 0.574, motivated by the asymptotic optimal scaling results of \citet{roberts1998optimal}.
We hold the step size fixed thereafter.
We compute point predictions by integrating out the latent factors and simulate predictive intervals as described in the Supplementary Material.
For DART, we use 200 trees.
We discard the first 2,000 iterations and retain 4,000 draws.
We average the regression function draws for point prediction and add independent Gaussian noise with the corresponding sampled residual variance for interval prediction.

In each of 100 replications per setting, all methods share a training sample of 500 observations and an independent test sample of size \(N=500\).
Let \({\rm PI}_i\) denote the equal-tailed 95\% posterior predictive interval for the \(i\)th test observation.
For each replication, we compute the test root mean squared error (RMSE), empirical coverage probability (CP) and average interval width (AIW) as follows.
$$
\mathrm{RMSE}^2=\frac1N\sum_{i=1}^N(y_i-\widehat y_i)^2,\quad
\mathrm{CP}=\frac{1}{N}\sum_{i=1}^N \mathbf{1}\{ y_i\in {\rm PI}_i\},\quad
\mathrm{AIW}=\frac{1}{N}\sum_{i=1}^N |{\rm PI}_i|.
$$
We report the mean of each measure over 100 replications.

\subsection{Simulation results}

Table~\ref{tab:tori-sim-rmse} reports mean test RMSE for dense and sparse interactions.
Since the number of active interactions affects the scale of the response, we compare methods within each setting.
The three factor models all yield lower mean RMSE than DART, and their relative advantage over DART increases with factor strength when all loadings are nonzero.
With dense loadings, S-TORI tends to outperform TORI when there are few factors, whereas TORI often has a slight advantage when there are many.
The relative performance of TORI and S-TORI depends more on the sparsity of the loadings than on that of the interactions.
With factor strength fixed at its highest level, the mean RMSE of TORI increases substantially when each factor loads on only a few predictors, whereas that of S-TORI changes little.
In these settings, S-TORI achieves the lowest mean RMSE at every factor dimension under both dense and sparse interactions.
FIN, which encourages sparse loadings through its DL prior, performs nearly as well as S-TORI.

% Table: RMSE
\begin{table}[!htbp]
\centering
\begin{singlespace}
\caption{Mean test RMSE for dense and sparse interactions. Bold entries indicate the lowest mean RMSE for each interaction density within each row.}
\label{tab:tori-sim-rmse}
\smallskip
%\small
\setlength{\tabcolsep}{2pt}
\renewcommand{\arraystretch}{1.07}
\begin{tabular*}{\linewidth}{@{\extracolsep{\fill}}rccrrrrrrrr@{}}
\toprule
 & & & \multicolumn{4}{c}{Dense interactions} & \multicolumn{4}{c}{Sparse interactions} \\
\cmidrule(lr){4-7}\cmidrule(l){8-11}
\(K_0\) & \(\rho_X\) & \(d_\Lambda\) & S-TORI & TORI & FIN & DART & S-TORI & TORI & FIN & DART \\
\midrule
5 & 0.3 & 1.0 & \textbf{21.60} & 22.19 & 22.91 & 24.51 & \textbf{10.98} & 11.24 & 11.52 & 12.30 \\
 & 0.5 & 1.0 & \textbf{18.58} & 19.24 & 19.88 & 22.40 & \textbf{9.43} & 9.68 & 9.92 & 11.15 \\
 & 0.7 & 1.0 & \textbf{14.55} & 15.09 & 16.00 & 18.90 & \textbf{7.42} & 7.62 & 7.90 & 9.44 \\
 & 0.9 & 1.0 & 8.70 & 8.98 & \textbf{8.64} & 14.12 & 4.52 & 4.61 & \textbf{4.49} & 7.13 \\
 & 0.9 & 0.3 & \textbf{8.92} & 9.24 & 9.39 & 14.17 & \textbf{4.52} & 4.62 & 4.73 & 7.10 \\
 & 0.9 & 0.1 & \textbf{9.15} & 11.36 & 9.52 & 13.55 & \textbf{4.36} & 5.22 & 4.64 & 6.39 \\
\midrule
10 & 0.3 & 1.0 & 22.45 & \textbf{22.43} & 23.82 & 24.64 & \textbf{11.44} & \textbf{11.44} & 11.96 & 12.58 \\
 & 0.5 & 1.0 & \textbf{19.94} & 20.35 & 21.14 & 23.83 & \textbf{10.13} & 10.20 & 10.57 & 11.89 \\
 & 0.7 & 1.0 & \textbf{16.12} & 16.56 & 17.25 & 21.45 & \textbf{8.18} & 8.22 & 8.53 & 10.69 \\
 & 0.9 & 1.0 & \textbf{9.75} & 10.04 & 10.22 & 17.21 & \textbf{4.98} & 5.05 & 5.22 & 8.77 \\
 & 0.9 & 0.3 & \textbf{9.71} & 10.00 & 9.82 & 16.83 & \textbf{4.98} & 5.07 & 5.03 & 8.57 \\
 & 0.9 & 0.1 & \textbf{9.93} & 13.06 & 10.16 & 16.58 & \textbf{5.02} & 6.32 & 5.06 & 7.64 \\
\midrule
15 & 0.3 & 1.0 & 22.71 & \textbf{22.44} & 24.18 & 24.65 & 11.63 & \textbf{11.46} & 12.16 & 12.65 \\
 & 0.5 & 1.0 & 20.88 & \textbf{20.21} & 22.32 & 24.30 & 10.64 & \textbf{10.36} & 11.10 & 12.25 \\
 & 0.7 & 1.0 & 17.27 & \textbf{17.02} & 18.43 & 22.98 & 8.72 & \textbf{8.57} & 9.10 & 11.37 \\
 & 0.9 & 1.0 & \textbf{10.57} & 10.60 & 11.33 & 19.63 & 5.40 & \textbf{5.32} & 5.81 & 9.80 \\
 & 0.9 & 0.3 & 10.55 & \textbf{10.43} & 10.93 & 19.05 & 5.36 & \textbf{5.24} & 5.45 & 9.48 \\
 & 0.9 & 0.1 & \textbf{10.98} & 15.43 & 11.15 & 19.18 & \textbf{5.26} & 6.41 & 5.52 & 8.75 \\
\bottomrule
\end{tabular*}
\end{singlespace}
\end{table}

Table~\ref{tab:tori-sim-intervals} reports CP (\%) and AIW for both dense and sparse interactions.
S-TORI consistently produces the narrowest predictive intervals across all settings.
When the number of factors is small, S-TORI achieves coverage comparable to that of TORI.
As the number of factors increases, the difference in coverage between the two methods becomes more pronounced, with TORI achieving higher coverage, particularly under dense interactions.
The comparison with FIN further highlights the distinction between point and interval prediction.
When the loadings are highly sparse, FIN and S-TORI exhibit similar point prediction accuracy, yet FIN produces wider intervals with higher coverage, sometimes exceeding the nominal level.
Wider intervals, however, do not necessarily ensure nominal coverage, as illustrated by DART, which produces the widest intervals but still exhibits undercoverage when the factor structure is strong and the loadings are dense.

% Table: Interval
\begin{table}[!htbp]
\centering
\singlespacing
\caption{Empirical coverage probability (CP, \%) and average interval width (AIW) of 95\% predictive intervals for dense and sparse interactions.}
\label{tab:tori-sim-intervals}
\smallskip
%\footnotesize
\setlength{\tabcolsep}{5pt}
\renewcommand{\arraystretch}{0.96}
\begin{tabular}{@{}rccc r@{\hspace{6pt}}r*{3}{@{\hspace{16pt}}r@{\hspace{6pt}}r}@{}}
\toprule
 & & & & \multicolumn{2}{c}{S-TORI} & \multicolumn{2}{c}{TORI} & \multicolumn{2}{c}{FIN} & \multicolumn{2}{c@{}}{DART} \\
\cmidrule(lr){5-6}\cmidrule(lr){7-8}\cmidrule(lr){9-10}\cmidrule(l){11-12}
$K_0$ & $\rho_X$ & $d_\Lambda$ & Interactions & CP & AIW & CP & AIW & CP & AIW & CP & AIW \\
\midrule
5 & 0.3 & 1.0 & Dense & 93.0 & 80.6 & 93.2 & 83.4 & 97.9 & 110.4 & 93.8 & 93.2 \\
  &     &     & Sparse & 93.1 & 40.8 & 93.4 & 42.3 & 98.1 & 57.3 & 93.6 & 46.1 \\
\addlinespace[1pt]
 & 0.5 & 1.0 & Dense & 92.8 & 69.1 & 93.3 & 72.0 & 97.8 & 95.5 & 93.2 & 81.8 \\
  &     &     & Sparse & 93.0 & 35.2 & 93.4 & 36.4 & 98.2 & 49.3 & 92.8 & 40.2 \\
\addlinespace[1pt]
 & 0.7 & 1.0 & Dense & 93.3 & 54.6 & 93.5 & 56.9 & 98.1 & 76.7 & 91.9 & 64.1 \\
  &     &     & Sparse & 93.5 & 28.0 & 93.4 & 28.6 & 98.4 & 39.4 & 91.6 & 31.7 \\
\addlinespace[1pt]
 & 0.9 & 1.0 & Dense & 93.8 & 32.9 & 93.3 & 33.4 & 94.1 & 33.7 & 89.5 & 41.6 \\
  &     &     & Sparse & 93.9 & 17.2 & 93.5 & 17.3 & 94.1 & 17.6 & 89.0 & 21.1 \\
\addlinespace[1pt]
 & 0.9 & 0.3 & Dense & 93.6 & 33.1 & 93.3 & 33.9 & 98.0 & 44.4 & 89.3 & 42.0 \\
  &     &     & Sparse & 94.4 & 17.4 & 93.8 & 17.4 & 98.3 & 22.9 & 89.3 & 21.0 \\
\addlinespace[1pt]
 & 0.9 & 0.1 & Dense & 94.2 & 34.3 & 93.6 & 42.5 & 98.5 & 47.4 & 90.8 & 42.4 \\
  &     &     & Sparse & 94.9 & 17.3 & 93.9 & 19.8 & 98.9 & 24.1 & 90.8 & 19.7 \\
\midrule
10 & 0.3 & 1.0 & Dense & 91.8 & 79.5 & 93.0 & 82.2 & 97.2 & 109.8 & 94.0 & 94.2 \\
  &     &     & Sparse & 92.2 & 41.0 & 92.9 & 41.9 & 97.6 & 56.9 & 93.7 & 47.6 \\
\addlinespace[1pt]
 & 0.5 & 1.0 & Dense & 91.3 & 69.7 & 92.8 & 73.2 & 96.7 & 93.4 & 93.8 & 89.8 \\
  &     &     & Sparse & 91.8 & 35.9 & 93.0 & 37.4 & 97.3 & 48.6 & 93.3 & 43.8 \\
\addlinespace[1pt]
 & 0.7 & 1.0 & Dense & 91.1 & 55.9 & 92.8 & 59.4 & 96.5 & 74.1 & 93.0 & 77.5 \\
  &     &     & Sparse & 91.8 & 29.0 & 93.2 & 30.2 & 97.3 & 38.7 & 92.6 & 37.8 \\
\addlinespace[1pt]
 & 0.9 & 1.0 & Dense & 91.7 & 34.3 & 92.9 & 35.9 & 93.7 & 37.4 & 89.8 & 53.6 \\
  &     &     & Sparse & 92.6 & 18.0 & 93.1 & 18.4 & 94.0 & 19.4 & 89.8 & 27.2 \\
\addlinespace[1pt]
 & 0.9 & 0.3 & Dense & 91.7 & 34.0 & 92.9 & 35.6 & 94.4 & 37.9 & 90.3 & 53.8 \\
  &     &     & Sparse & 92.7 & 18.0 & 93.3 & 18.4 & 95.3 & 20.2 & 90.1 & 26.9 \\
\addlinespace[1pt]
 & 0.9 & 0.1 & Dense & 92.1 & 35.0 & 93.2 & 47.9 & 97.4 & 45.6 & 91.5 & 54.9 \\
  &     &     & Sparse & 93.0 & 18.4 & 93.5 & 23.5 & 97.8 & 23.5 & 91.2 & 24.8 \\
\midrule
15 & 0.3 & 1.0 & Dense & 91.6 & 79.7 & 93.1 & 82.6 & 97.2 & 111.6 & 94.1 & 94.3 \\
  &     &     & Sparse & 91.5 & 40.7 & 92.8 & 41.8 & 97.7 & 58.1 & 93.9 & 48.1 \\
\addlinespace[1pt]
 & 0.5 & 1.0 & Dense & 89.9 & 68.6 & 92.0 & 71.2 & 95.8 & 93.5 & 93.9 & 92.8 \\
  &     &     & Sparse & 90.6 & 35.8 & 91.9 & 36.4 & 96.6 & 48.8 & 93.8 & 46.4 \\
\addlinespace[1pt]
 & 0.7 & 1.0 & Dense & 89.1 & 55.5 & 91.9 & 59.0 & 94.6 & 72.0 & 93.6 & 85.8 \\
  &     &     & Sparse & 90.5 & 29.2 & 92.2 & 30.0 & 96.0 & 38.2 & 93.4 & 42.0 \\
\addlinespace[1pt]
 & 0.9 & 1.0 & Dense & 90.1 & 34.9 & 92.4 & 36.9 & 93.8 & 41.7 & 92.1 & 67.8 \\
  &     &     & Sparse & 91.7 & 18.6 & 93.1 & 19.0 & 94.0 & 21.5 & 91.8 & 33.3 \\
\addlinespace[1pt]
 & 0.9 & 0.3 & Dense & 89.6 & 34.2 & 92.0 & 36.0 & 90.6 & 37.0 & 92.0 & 65.9 \\
  &     &     & Sparse & 91.8 & 18.5 & 93.0 & 18.7 & 92.8 & 20.1 & 91.6 & 32.0 \\
\addlinespace[1pt]
 & 0.9 & 0.1 & Dense & 90.5 & 36.5 & 92.8 & 55.6 & 94.5 & 43.3 & 92.6 & 67.8 \\
  &     &     & Sparse & 92.7 & 18.9 & 93.8 & 23.9 & 96.1 & 23.0 & 92.1 & 30.0 \\
\bottomrule
\end{tabular}
\end{table}

%----------------------------------------------%
%            Real Data Examples                %
%----------------------------------------------%
\section{Real Data Examples}
\label{sec:real-data}

We compare TORI, S-TORI, FIN, and DART (used in Section~\ref{sec:simulation}) on three datasets with similar numbers of predictors but substantially different sample sizes and predictor correlation structures.
The Communities and Crime dataset contains several groups of correlated socioeconomic variables, with the sample size considerably larger than the number of predictors.
The Tecator dataset exhibits an exceptionally strong factor structure, with the first principal component explaining nearly all the variation in the predictors.
The Nutrimouse dataset provides a high-dimensional setting in which the number of predictors exceeds the sample size.

We evaluate predictive performance using cross-validation, with identical folds for all methods and choices of $K$ within each dataset.
We standardize the predictors and response using only the training data.
For TORI and S-TORI, we use the same prior hyperparameters as in Section~\ref{subsec:sim-design}.
For FIN, we assign independent $\operatorname{IG}(2,1)$ priors to the predictor and response error variances for Communities and Crime and Tecator, and $\operatorname{IG}(0.5,0.5)$ priors for Nutrimouse.
For each factor model, we estimate the posterior predictive mean using all $K$ factors and the final $1{,}000$ of $5{,}000$ MCMC draws.
For DART, we use the same settings as in Section~\ref{subsec:sim-design}, except that we retain $3{,}000$ posterior draws for Nutrimouse.
We pool the held-out predictions to compute the root mean squared error (RMSE) and mean absolute error (MAE) on the original response scale.
We report the factor dimension $K$ and the effective factor dimension $K_{\mathrm{eff}}(0.90)$ averaged over folds.

\subsection{Communities and Crime data}
\label{subsec:crime}

\begin{figure}[!htbp]
\centering
\includegraphics[width=0.6\linewidth]{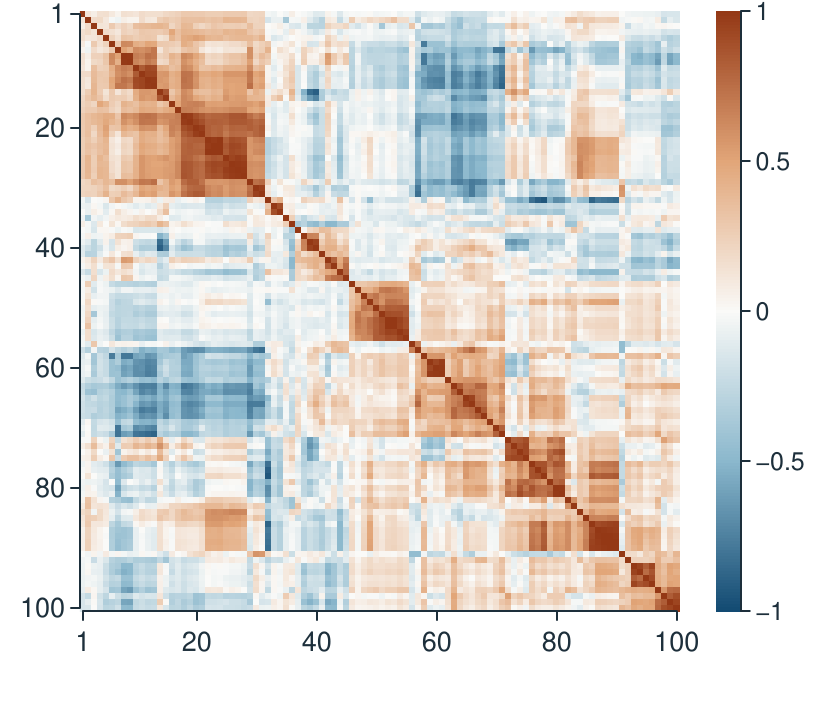}
\caption{Sample Pearson correlation matrix of the 100 predictors in the Communities and Crime dataset.
The predictors are ordered by hierarchical clustering using average linkage and dissimilarity $1-r$, where $r$ denotes the sample Pearson correlation.
Red and blue indicate positive and negative correlations, respectively.}
\label{fig:crime-cor}
\end{figure}

We use the preprocessed version of the Communities and Crime dataset \citep{redmond2002communities} available as \texttt{communities.and.crime} in the R package \texttt{fairml}.
Our goal is to predict the normalized violent crime rate per capita (\texttt{ViolentCrimesPerPop}) in $1{,}969$ US communities.
We exclude \texttt{state}, \texttt{county}, and \texttt{fold} and use the remaining 100 variables as predictors.
These include measures of income, education, housing and employment, many of which are correlated.
Figure~\ref{fig:crime-cor} displays the sample correlation matrix of the 100 predictors.
Several groups of positively correlated predictors are apparent, together with negative correlations between some of these groups.

We perform five-fold cross-validation by randomly permuting the observations and assigning them cyclically to five folds.
For each training set, let $K_{90}$ denote the smallest number of principal components that collectively explain more than 90\% of the variance of the standardized predictors.
We set $K=K_{90}$ for FIN and $K=\max\{20,K_{90}\}$ for TORI and S-TORI.
In this application, these rules yield the same number of factors for all three factor models within each training set.
One community has a missing value for a single predictor.
When this community belongs to the training set, we perform a single imputation by predictive mean matching solely to compute the correlation matrix used for factor selection.
The factor models treat this entry as missing during MCMC estimation and condition only on the observed predictors when making predictions.
For DART, we replace the missing value with the training mean of the corresponding predictor.

Table~\ref{tab:crime} shows that S-TORI and DART achieve comparable predictive performance, with S-TORI yielding a slightly lower RMSE and DART a slightly lower MAE.
It is particularly noteworthy that S-TORI achieves predictive accuracy comparable to that of a flexible ensemble of regression trees while retaining a relatively simple and explicit quadratic regression structure in the latent factors.
Among the three factor models, S-TORI achieves the lowest RMSE and MAE as well as the smallest effective factor dimension.
The comparison with TORI suggests that incorporating horseshoe-type shrinkage within each factor level can improve predictive accuracy while concentrating the joint structure of the predictors and response in fewer latent factors.

\begin{table}[!htbp]
\centering
\begin{singlespace}
\caption{Five-fold cross-validation for Communities and Crime. $K$ and $K_{\mathrm{eff}}$ denote the average factor dimension and effective factor dimension at the 90\% threshold, respectively. Bold entries indicate the lowest error in each column.}
\label{tab:crime}
\smallskip
\normalsize
\setlength{\tabcolsep}{10pt}
\renewcommand{\arraystretch}{1.15}
\begin{tabular}{@{}lrrrr@{}}
\toprule
Method & RMSE & MAE & $K$ & $K_{\mathrm{eff}}$ \\
\midrule
S-TORI & \textbf{0.1367} & 0.0939          & 22.8 &  8.0 \\
TORI   & 0.1429          & 0.0989          & 22.8 &  9.2 \\
FIN    & 0.1636          & 0.1132          & 22.8 & 10.8 \\
DART   & 0.1371          & \textbf{0.0925} & ---  & ---  \\
\bottomrule
\end{tabular}
\end{singlespace}
\end{table}

\subsection{Tecator data}
\label{subsec:tecator}

\begin{figure}[!htbp]
\centering
\includegraphics[width=0.5\linewidth]{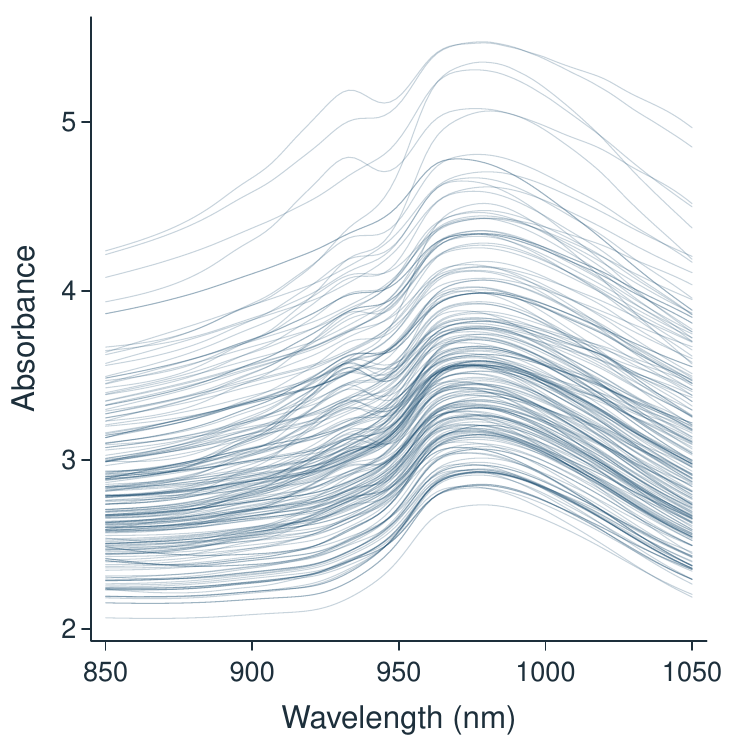}
\caption{Near-infrared absorbance spectra for the 215 meat samples in the Tecator dataset.
Each curve represents the absorbance of an individual sample measured at 100 wavelengths between 850 and 1,050~nm.}
\label{fig:tecator}
\end{figure}

We use the \texttt{tecator} dataset from the R package \texttt{fda.usc} to predict the fat content of 215 meat samples from their near-infrared absorbance spectra.
The spectra were recorded at 100 wavelengths between 850 and 1,050~nm using a Tecator Infratec Food and Feed Analyzer \citep{borggaard1992optimal}.
As illustrated in Figure~\ref{fig:tecator}, the spectra vary smoothly across wavelengths.
The first principal component of the predictor correlation matrix explains nearly all of the variability in the predictors.
This dataset therefore provides an interesting setting for examining whether a small number of factors sufficient to explain the variability in the predictors is also adequate for predicting the response.

As in the Communities and Crime analysis, we randomly permute the observations and assign them cyclically to five folds.
We first fit FIN using the factor selection criterion proposed by \citet{ferrari2021fin}, which selects $K=1$ for these data.
We additionally fit FIN, TORI, and S-TORI with $K=10$ and $K=20$, both substantially larger than the dimension suggested by this criterion.
This comparison allows us to investigate the sensitivity of predictive performance to the choice of factor dimension and assess the ability of the proposed shrinkage mechanisms to accommodate relatively large truncation levels.

\begin{table}[!htbp]
\centering
\begin{singlespace}
\caption{Five-fold cross-validation for Tecator. Prediction errors are expressed in percentage points of fat content. $K_{\mathrm{eff}}$ denotes the average effective factor dimension at the 90\% threshold. Bold entries indicate the lowest error in each column.}
\label{tab:tecator}
\smallskip
\normalsize
\setlength{\tabcolsep}{10pt}
\renewcommand{\arraystretch}{1.15}
\begin{tabular}{@{}lrrrr@{}}
\toprule
Method & RMSE & MAE & $K$ & $K_{\mathrm{eff}}$ \\
\midrule
S-TORI & 3.95          & 3.18          & 10  & 3.0 \\
S-TORI & 4.02          & 3.25          & 20  & 3.0 \\
TORI   & 3.89          & 3.08          & 10  & 3.2 \\
TORI   & \textbf{3.83} & \textbf{3.02} & 20  & 3.2 \\
FIN    & 11.40         & 9.12          & 1   & 1.0 \\
FIN    & 4.12          & 3.12          & 10  & 4.2 \\
FIN    & 256.2         & 153.6         & 20  & 7.0 \\
DART   & 9.76          & 7.99          & --- & --- \\
\bottomrule
\end{tabular}
\end{singlespace}
\end{table}

Table~\ref{tab:tecator} shows that both TORI and S-TORI substantially outperform DART and FIN with the number of factors selected according to \citet{ferrari2021fin}.
Among the methods considered, TORI achieves the lowest RMSE and MAE, suggesting that the additional flexibility of horseshoe-type shrinkage offers little predictive advantage for these data.
For both proposed methods, predictive accuracy and effective factor dimension remain remarkably stable as the truncation level doubles.
These results suggest that the shared ordered shrinkage mechanism effectively controls model complexity even when the truncation level is set substantially higher than the effective factor dimension.

The predictive performance of FIN, on the other hand, is highly sensitive to the choice of factor dimension.
Increasing the number of factors beyond that selected by the variance-explained criterion substantially improves predictive accuracy, bringing its performance close to that of the proposed methods.
This finding suggests that directions accounting for relatively little variation in the predictors may nevertheless contain important information about the response.
Further increasing the number of factors, however, leads to a substantial deterioration in predictive performance.
One possible explanation is that the absence of factor-specific ordered shrinkage in FIN allows the rapidly growing number of quadratic terms to contribute excessively to the predicted response.

\subsection{Nutrimouse data}
\label{subsec:nutrimouse}

\begin{figure}[!htbp]
\centering
\includegraphics[width=0.6\linewidth]{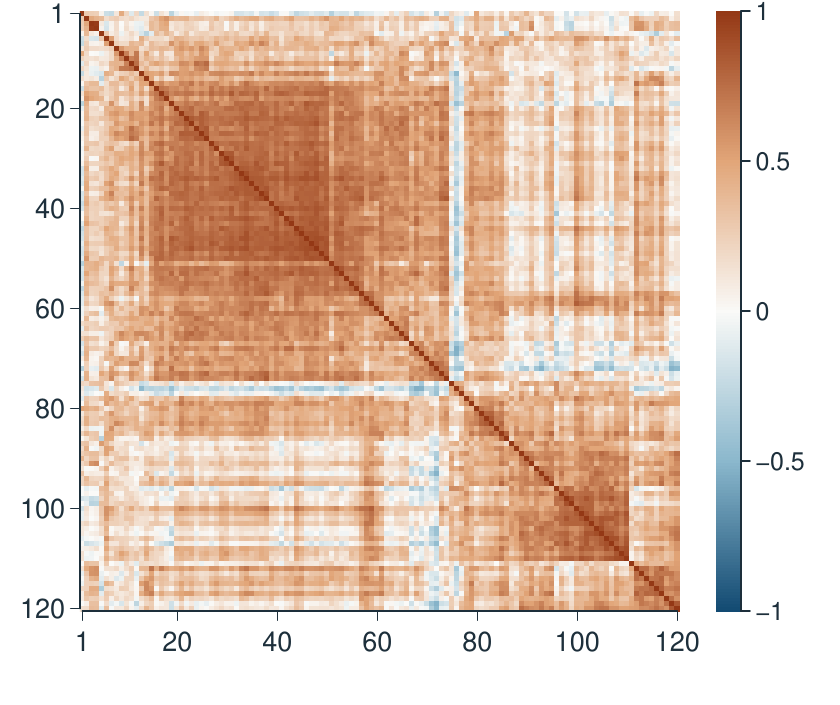}
\caption{Sample Pearson correlation matrix of the 120 gene expression measurements in the Nutrimouse dataset.
The predictors are ordered by hierarchical clustering using average linkage and dissimilarity $1-r$, where $r$ denotes the sample Pearson correlation.
Red and blue indicate positive and negative correlations, respectively.}
\label{fig:nutrimouse-cor}
\end{figure}

The Nutrimouse study \citep{martin2007novel} measured hepatic gene expression and fatty acid composition in 40 mice.
We use all 120 gene expression measurements in the \texttt{nutrimouse} dataset from the R package \texttt{CCA} to predict the concentration of docosahexaenoic acid (DHA, C22:6n-3).
With $p=120$ predictors and only $n=40$ observations, this dataset provides a high-dimensional setting ($p>n$) in which to assess the predictive performance of the proposed methods.
A full quadratic regression on the observed predictors would require $120+120(121)/2=7{,}380$ coefficients in addition to the intercept.
Figure~\ref{fig:nutrimouse-cor} displays the sample correlation matrix of the 120 gene expression measurements.
A large group of genes exhibits strong positive correlations, suggesting substantial shared variation among the predictors despite the high dimensionality of the data.

The five diets and two genotypes define ten groups of four mice.
We perform stratified four-fold cross-validation by randomly permuting the four fold labels within each group, thereby holding out one mouse from each group in every fold.
This leaves 30 mice for training and 10 for testing, so that the number of predictors is four times the training sample size.
We set $K=15$ for TORI and S-TORI.
For FIN, we use the same factor selection criterion as in Section~\ref{subsec:sim-design}, with an upper bound of 15.

\begin{table}[!htbp]
\centering
\begin{singlespace}
\caption{Stratified four-fold cross-validation for Nutrimouse. Prediction errors are expressed on the original DHA scale. $K$ and $K_{\mathrm{eff}}$ denote the average factor dimension and effective factor dimension at the 90\% threshold, respectively. Bold entries indicate the lowest error in each column.}
\label{tab:nutrimouse}
\smallskip
\normalsize
\setlength{\tabcolsep}{10pt}
\renewcommand{\arraystretch}{1.15}
\begin{tabular}{@{}lrrrr@{}}
\toprule
Method & RMSE & MAE & $K$ & $K_{\mathrm{eff}}$ \\
\midrule
S-TORI & \textbf{3.63} & \textbf{2.82} & 15.0 & 5.0 \\
TORI   & 3.97          & 3.05          & 15.0 & 4.8 \\
FIN    & 48.76         & 35.81         & 13.5 & 9.0 \\
DART   & 5.14          & 4.32          & ---  & --- \\
\bottomrule
\end{tabular}
\end{singlespace}
\end{table}

Table~\ref{tab:nutrimouse} shows that both TORI and S-TORI substantially outperform FIN and DART, with S-TORI achieving the lowest RMSE and MAE.
These results suggest that the proposed shared shrinkage structure can be particularly useful in high-dimensional settings where the sample size is limited relative to the number of predictors.
Interestingly, S-TORI achieves better predictive performance than TORI despite having a slightly larger effective factor dimension.
This finding suggests that the additional flexibility of horseshoe-type shrinkage within each factor level may improve predictive accuracy even when the effective factor dimension remains largely unchanged.

\section{Discussion}
\label{sec:discussion}

In this study, we extended the FIN model of \citet{ferrari2021fin} by introducing a shared ordered shrinkage structure across the factor loadings and the linear and quadratic regression coefficients.
We established the well-definedness of the infinite models, derived truncation error bounds, and proved posterior consistency.
Our simulation studies demonstrated that the predictive advantage of the proposed methods over DART generally increases with the strength of the factor structure and that the additional flexibility of S-TORI is particularly beneficial when the factor loading matrix is highly sparse.

The three real data applications highlighted complementary features of the proposed methods.
In Communities and Crime, S-TORI achieved predictive accuracy comparable to that of DART while retaining a relatively simple and explicit quadratic regression structure.
The Tecator analysis demonstrated the robustness of both proposed methods to the choice of truncation level in terms of predictive accuracy and effective factor dimension.
In the high-dimensional Nutrimouse application, S-TORI achieved the best predictive performance among the competing methods, further suggesting the potential benefits of accommodating within-factor sparsity when the sample size is limited.

Several directions for future research remain.
First, extending the proposed framework to accommodate nominal predictors and responses or ordinal variables with unknown thresholds would broaden its applicability.
Second, the joint Gram matrix used to determine the effective factor dimension currently assigns equal weights to the three parameter blocks after trace normalization.
Alternative weighting schemes could account for the relative contributions of the linear and quadratic components to the response variance.
Investigating how these weights affect the estimated effective dimension would help clarify the balance between predictor structure and predictive relevance.

Finally, the shared shrinkage structure developed in this study could be extended beyond quadratic regression to more general nonlinear relationships between latent factors and the response.
For example, flexible basis expansions could accommodate nonlinear effects of individual factors and their interactions while retaining a common shrinkage mechanism across the predictor and response models.
Such extensions would provide a more flexible framework for nonlinear regression with high-dimensional predictors while preserving the ability to infer an effective low-dimensional representation.

% Acknowledgments
\section*{Acknowledgments}
Shonosuke Sugasawa was partially supported by JSPS KAKENHI Grant Numbers 24K21420 and 25H00546.

% Reference 
\bibliographystyle{chicago}
\bibliography{ref}

\begin{thebibliography}{}

\bibitem[\protect\citeauthoryear{Awaya, Sasaki, Kobayashi, and Sugasawa}{Awaya et~al.}{2026}]{awaya2026tree}
Awaya, N., K.~Sasaki, G.~Kobayashi, and S.~Sugasawa (2026).
\newblock Tree-embedded {Bayesian} factor models for multidimensional categorical distributions.
\newblock {\em arXiv preprint arXiv:2603.02502\/}.

\bibitem[\protect\citeauthoryear{Bhattacharya and Dunson}{Bhattacharya and Dunson}{2011}]{bhattacharya2011sparse}
Bhattacharya, A. and D.~B. Dunson (2011).
\newblock Sparse {Bayesian} infinite factor models.
\newblock {\em Biometrika\/}~{\em 98\/}(2), 291--306.

\bibitem[\protect\citeauthoryear{Bhattacharya, Pati, Pillai, and Dunson}{Bhattacharya et~al.}{2015}]{bhattacharya2015dirichlet}
Bhattacharya, A., D.~Pati, N.~S. Pillai, and D.~B. Dunson (2015).
\newblock Dirichlet--laplace priors for optimal shrinkage.
\newblock {\em Journal of the American Statistical Association\/}~{\em 110\/}(512), 1479--1490.

\bibitem[\protect\citeauthoryear{Borggaard and Thodberg}{Borggaard and Thodberg}{1992}]{borggaard1992optimal}
Borggaard, C. and H.~H. Thodberg (1992).
\newblock Optimal minimal neural interpretation of spectra.
\newblock {\em Analytical Chemistry\/}~{\em 64\/}(5), 545--551.

\bibitem[\protect\citeauthoryear{Carvalho, Chang, Lucas, Nevins, Wang, and West}{Carvalho et~al.}{2008}]{carvalho2008high}
Carvalho, C.~M., J.~Chang, J.~E. Lucas, J.~R. Nevins, Q.~Wang, and M.~West (2008).
\newblock High-dimensional sparse factor modeling: Applications in gene expression genomics.
\newblock {\em Journal of the American Statistical Association\/}~{\em 103\/}(484), 1438--1456.

\bibitem[\protect\citeauthoryear{Carvalho, Polson, and Scott}{Carvalho et~al.}{2009}]{carvalho2009handling}
Carvalho, C.~M., N.~G. Polson, and J.~G. Scott (2009).
\newblock Handling sparsity via the horseshoe.
\newblock In {\em Artificial intelligence and statistics}, pp.\  73--80. PMLR.

\bibitem[\protect\citeauthoryear{Carvalho, Polson, and Scott}{Carvalho et~al.}{2010}]{carvalho2010horseshoe}
Carvalho, C.~M., N.~G. Polson, and J.~G. Scott (2010).
\newblock The horseshoe estimator for sparse signals.
\newblock {\em Biometrika\/}~{\em 97\/}(2), 465--480.

\bibitem[\protect\citeauthoryear{Colicino, Ferrari, Cowell, Niedzwiecki, Foppa~Pedretti, Joshi, Wright, and Wright}{Colicino et~al.}{2021}]{colicino2021metabolome}
Colicino, E., F.~Ferrari, W.~Cowell, M.~M. Niedzwiecki, N.~Foppa~Pedretti, A.~Joshi, R.~O. Wright, and R.~J. Wright (2021).
\newblock Non-linear and non-additive associations between the pregnancy metabolome and birthweight.
\newblock {\em Environment International\/}~{\em 156}, 106750.

\bibitem[\protect\citeauthoryear{De~Vito, Bellio, Trippa, and Parmigiani}{De~Vito et~al.}{2021}]{devito2021bayesian}
De~Vito, R., R.~Bellio, L.~Trippa, and G.~Parmigiani (2021).
\newblock {Bayesian} multistudy factor analysis for high-throughput biological data.
\newblock {\em The Annals of Applied Statistics\/}~{\em 15\/}(4), 1723--1741.

\bibitem[\protect\citeauthoryear{Ferrari and Dunson}{Ferrari and Dunson}{2020}]{ferrari2020identifying}
Ferrari, F. and D.~B. Dunson (2020).
\newblock Identifying main effects and interactions among exposures using {Gaussian} processes.
\newblock {\em The Annals of Applied Statistics\/}~{\em 14\/}(4), 1743--1758.

\bibitem[\protect\citeauthoryear{Ferrari and Dunson}{Ferrari and Dunson}{2021}]{ferrari2021fin}
Ferrari, F. and D.~B. Dunson (2021).
\newblock Bayesian factor analysis for inference on interactions.
\newblock {\em Journal of the American Statistical Association\/}~{\em 116\/}(535), 1521--1532.

\bibitem[\protect\citeauthoryear{Forsberg, Bloom, Sadhu, Kruglyak, and Carlborg}{Forsberg et~al.}{2017}]{forsberg2017accounting}
Forsberg, S. K.~G., J.~S. Bloom, M.~J. Sadhu, L.~Kruglyak, and {\"O}.~Carlborg (2017).
\newblock Accounting for genetic interactions improves modeling of individual quantitative trait phenotypes in yeast.
\newblock {\em Nature Genetics\/}~{\em 49\/}(4), 497--503.

\bibitem[\protect\citeauthoryear{Fr{\"u}hwirth-Schnatter, Hosszejni, and Lopes}{Fr{\"u}hwirth-Schnatter et~al.}{2025}]{fruhwirth2025sparse}
Fr{\"u}hwirth-Schnatter, S., D.~Hosszejni, and H.~F. Lopes (2025).
\newblock Sparse {Bayesian} factor analysis when the number of factors is unknown (with discussion).
\newblock {\em Bayesian Analysis\/}~{\em 20\/}(1), 213--344.

\bibitem[\protect\citeauthoryear{Hahn, Carvalho, and Mukherjee}{Hahn et~al.}{2013}]{hahn2013partial}
Hahn, P.~R., C.~M. Carvalho, and S.~Mukherjee (2013).
\newblock Partial factor modeling: Predictor-dependent shrinkage for linear regression.
\newblock {\em Journal of the American Statistical Association\/}~{\em 108\/}(503), 999--1008.

\bibitem[\protect\citeauthoryear{Jolliffe}{Jolliffe}{1982}]{jolliffe1982note}
Jolliffe, I.~T. (1982).
\newblock A note on the use of principal components in regression.
\newblock {\em Journal of the Royal Statistical Society, Series C (Applied Statistics)\/}~{\em 31\/}(3), 300--303.

\bibitem[\protect\citeauthoryear{Legramanti, Durante, and Dunson}{Legramanti et~al.}{2020}]{legramanti2020cumulative}
Legramanti, S., D.~Durante, and D.~B. Dunson (2020).
\newblock {Bayesian} cumulative shrinkage for infinite factorizations.
\newblock {\em Biometrika\/}~{\em 107\/}(3), 745--752.

\bibitem[\protect\citeauthoryear{Linero}{Linero}{2018}]{linero2018bayesian}
Linero, A.~R. (2018).
\newblock {Bayesian} regression trees for high-dimensional prediction and variable selection.
\newblock {\em Journal of the American Statistical Association\/}~{\em 113\/}(522), 626--636.

\bibitem[\protect\citeauthoryear{Makalic and Schmidt}{Makalic and Schmidt}{2016}]{makalic2016simple}
Makalic, E. and D.~F. Schmidt (2016).
\newblock A simple sampler for the horseshoe estimator.
\newblock {\em IEEE Signal Processing Letters\/}~{\em 23\/}(1), 179--182.

\bibitem[\protect\citeauthoryear{Martin, Guillou, Lasserre, D{\'e}jean, Lan, Pascussi, Sancristobal, Legrand, Besse, and Pineau}{Martin et~al.}{2007}]{martin2007novel}
Martin, P. G.~P., H.~Guillou, F.~Lasserre, S.~D{\'e}jean, A.~Lan, J.-M. Pascussi, M.~Sancristobal, P.~Legrand, P.~Besse, and T.~Pineau (2007).
\newblock Novel aspects of {PPAR}$\alpha$-mediated regulation of lipid and xenobiotic metabolism revealed through a nutrigenomic study.
\newblock {\em Hepatology\/}~{\em 45\/}(3), 767--777.

\bibitem[\protect\citeauthoryear{Murray, Dunson, Carin, and Lucas}{Murray et~al.}{2013}]{murray2013copula}
Murray, J.~S., D.~B. Dunson, L.~Carin, and J.~E. Lucas (2013).
\newblock {Bayesian} {Gaussian} copula factor models for mixed data.
\newblock {\em Journal of the American Statistical Association\/}~{\em 108\/}(502), 656--665.

\bibitem[\protect\citeauthoryear{Palmer and Dunson}{Palmer and Dunson}{2025}]{palmer2025targeted}
Palmer, G. and D.~B. Dunson (2025).
\newblock Targeted empirical {Bayes} for more supervised joint factor analysis.
\newblock {arXiv}:2505.11351 [stat.ME].

\bibitem[\protect\citeauthoryear{Palmer, Herring, and Dunson}{Palmer et~al.}{2025}]{palmer2025lowrank}
Palmer, G., A.~H. Herring, and D.~B. Dunson (2025).
\newblock Low-rank longitudinal factor regression with application to chemical mixtures.
\newblock {\em The Annals of Applied Statistics\/}~{\em 19\/}(1), 769--797.

\bibitem[\protect\citeauthoryear{Quinn}{Quinn}{2004}]{quinn2004bayesian}
Quinn, K.~M. (2004).
\newblock {Bayesian} factor analysis for mixed ordinal and continuous responses.
\newblock {\em Political Analysis\/}~{\em 12\/}(4), 338--353.

\bibitem[\protect\citeauthoryear{Redmond}{Redmond}{2002}]{redmond2002communities}
Redmond, M. (2002).
\newblock {Communities and Crime}.
\newblock {UCI} Machine Learning Repository.
\newblock Data set, doi:10.24432/C53W3X.

\bibitem[\protect\citeauthoryear{Roberts and Rosenthal}{Roberts and Rosenthal}{1998}]{roberts1998optimal}
Roberts, G.~O. and J.~S. Rosenthal (1998).
\newblock Optimal scaling of discrete approximations to {Langevin} diffusions.
\newblock {\em Journal of the Royal Statistical Society: Series B (Statistical Methodology)\/}~{\em 60\/}(1), 255--268.

\bibitem[\protect\citeauthoryear{Roberts and Tweedie}{Roberts and Tweedie}{1996}]{roberts1996exponential}
Roberts, G.~O. and R.~L. Tweedie (1996).
\newblock Exponential convergence of {Langevin} distributions and their discrete approximations.
\newblock {\em Bernoulli\/}~{\em 2\/}(4), 341--363.

\bibitem[\protect\citeauthoryear{Schwartz}{Schwartz}{1965}]{schwartz1965bayes}
Schwartz, L. (1965).
\newblock On {Bayes} procedures.
\newblock {\em Zeitschrift f{\"u}r Wahrscheinlichkeitstheorie und Verwandte Gebiete\/}~{\em 4\/}(1), 10--26.

\bibitem[\protect\citeauthoryear{Stock and Watson}{Stock and Watson}{2002}]{stock2002forecasting}
Stock, J.~H. and M.~W. Watson (2002).
\newblock Forecasting using principal components from a large number of predictors.
\newblock {\em Journal of the American Statistical Association\/}~{\em 97\/}(460), 1167--1179.

\bibitem[\protect\citeauthoryear{West}{West}{2003}]{west2003bayesian}
West, M. (2003).
\newblock Bayesian factor regression models in the ``large p, small n'' paradigm.
\newblock In {\em Bayesian Statistics 7}, pp.\  733--742. Oxford University Press.

\bibitem[\protect\citeauthoryear{Zhang, Wang, and Shi}{Zhang et~al.}{2026}]{zhang2026nonlinear}
Zhang, Y., X.~Wang, and J.~Q. Shi (2026).
\newblock {Bayesian} analysis of nonlinear structured latent factor models with a {Gaussian} process prior.
\newblock {\em Journal of Multivariate Analysis\/}~{\em 212}, 105577.

\end{thebibliography}

\clearpage
%------------------------------------------------%
%            Supplementary Material              %
%------------------------------------------------%
\begingroup
%\linespread{1.12}\selectfont
\setlength{\emergencystretch}{1.5em}
\setcounter{page}{1}
\setcounter{section}{0}
\setcounter{subsection}{0}
\setcounter{equation}{0}
\setcounter{table}{0}
\setcounter{figure}{0}
\renewcommand{\thefigure}{S\arabic{figure}}
\renewcommand{\thesection}{S\arabic{section}}
\renewcommand{\thesubsection}{\thesection.\arabic{subsection}}
\renewcommand{\theequation}{S\arabic{equation}}
\renewcommand{\thetable}{S\arabic{table}}
\ifdefined\counterwithout
  \counterwithout*{equation}{section}
  \counterwithout*{table}{section}
\fi
\ifdefined\theHsection
  \renewcommand{\theHsection}{tori.supp.\arabic{section}}
  \renewcommand{\theHsubsection}{\theHsection.\arabic{subsection}}
  \renewcommand{\theHequation}{tori.supp.\arabic{equation}}
  \renewcommand{\theHtable}{tori.supp.\arabic{table}}
  \ifdefined\theHfigure
    \renewcommand{\theHfigure}{tori.supp.\arabic{figure}}
  \fi
\fi
\newcommand{\TORImainref}[2]{%
  \ifcsname r@#1\endcsname\ref{#1}\else#2\fi}

\begin{center}
  {\LARGE\bfseries Supplementary Material for ``\papertitle''\par}
\end{center}

\noindent
Section~\ref{app:stori:proofs} proves the results on shrinkage, truncation, and posterior consistency in Section~\TORImainref{sec:stori:theory}{2.4} of the main text.
Section~\ref{app:tori:computation} provides additional
details of the posterior computation described in
Section~\TORImainref{subsec:computation}{2.5}
of the main text, describes posterior prediction,
and derives the projection criterion for the
effective factor dimension.

% S1. Theory
\section{Proofs}\label{app:stori:proofs}

\subsection{Notation and parameter spaces}

Let \(p\) be fixed and all prior hyperparameters be positive.
Write \(\mathcal H_K=\{1,\ldots,K\}\) and \(\mathcal H_\infty=\mathbb N\) for the factor index sets.
For \(J\in\{K,\infty\}\), the continuous sampling model is
\begin{align}
 X_j&=\sum_{h\in\mathcal H_J}\lambda_{jh}\eta_h+e_j,
       \qquad j=1,\ldots,p,\nonumber\\
 Y&=\sum_{h\in\mathcal H_J}\omega_h\eta_h+
       \sum_{s,t\in\mathcal H_J}\Omega_{st}\eta_s\eta_t+e_y .
 \label{stori:eq:fin}
\end{align}
The factors are independent standard normals.
The errors are independent centered normals, independent of the factors, with variances \(v=(v_1,\ldots,v_p,v_y)\).
Write \(\Psi=\operatorname{diag}(v_1,\ldots,v_p)\) and \(\Theta=(\Lambda,\omega,\Omega,\Psi,\sigma_y^2)\), where \(v_j=\sigma_{x,j}^2\) and \(v_y=\sigma_y^2\) in the notation of the main text.
The variances have independent inverse-gamma priors with positive shapes and scales, independent of all coefficient parameters.

Let \(\mathcal I_h\) index the \(p+h+1\) free coefficients \(\lambda_{1h},\ldots,\lambda_{ph},\omega_h, \Omega_{1h},\ldots,\Omega_{hh}\).
The lower triangle of \(\Omega\) is determined by symmetry.
Put \(\mathcal I=\bigcup_{h\in\mathcal H_J}\mathcal I_h\).
Denote the coefficient indexed by \(a\in\mathcal I_h\) by \(\vartheta_a\) and set \(h(a)=h\).
Loadings and linear coefficients are unrestricted, and \(v>0\) componentwise.
For \(J=\infty\), we require \(\sum_{a\in\mathcal I}|\vartheta_a|<\infty\), which is equivalent to entrywise absolute summability of all three blocks.
Let \(\mathcal T_J\) denote this parameter space.
Equip it with the coordinate Borel sigma-field and use the metric
\begin{equation*}
 d(\Theta,\Theta')=\sum_{a\in\mathcal I}|\vartheta_a-\vartheta_a'|
                    +\|v-v'\|_1 .
\end{equation*}
This metric generates the coordinate Borel sigma-field because the space is separable, coordinates are continuous, and the sum is a limit of measurable partial sums.
We use \(\|\cdot\|_F\) for the Frobenius or Hilbert--Schmidt norm and \({}^*\) for the adjoint.

In both priors, \(\tau_h=\prod_{\ell=1}^h\delta_\ell\), where the independent increments have distributions \(\mathrm{Ga}(\alpha_\ell,1)\), with \(\alpha_1=a_1\) and \(\alpha_\ell=a_2\) for \(\ell\ge2\).
The gamma distribution is parametrized by shape and rate.
For each \(a\in\mathcal I\), write \(b(a)\in\{\lambda,\omega,\Omega\}\) for its block.
The coefficient has the representation
\[
 \vartheta_a=\tau_{h(a)}^{-1/2}U_aN_a,\qquad
 U_a=
 \begin{cases}
 \varphi_a^{-1/2}, & \text{TORI},\\
 \phi_{b(a)} S_a, & \text{S-TORI}.
 \end{cases}
\]
The \(N_a\) are independent standard normals.
The TORI local precisions \(\varphi_a\) are independent \(\mathrm{Ga}(\nu/2,\nu/2)\) variables.
The S-TORI scales \(\phi_b\) and \(S_a\) are independent standard half-Cauchy variables, one per block and one per free coefficient, respectively.
The underlying normals, increments, and scale variables are independent.
In particular, coefficients in the same S-TORI block share the same realization of \(\phi_b\).

\subsection{Proof of Proposition~\TORImainref{stori:p:density}{1}}
\label{app:proof-prp1}

We fix \(h\) throughout the argument.
Under S-TORI, the absolute value of a coefficient has the same distribution as $R=|N|\,S\,\phi\prod_{\ell=1}^h D_\ell$, where $D_\ell=\delta_\ell^{-1/2}$ and the factors in the product are independent and positive.
The corresponding probability density functions are given by
\[
 f_{|N|}(z) = \sqrt{\frac{2}{\pi}}e^{-z^2/2},\quad
 f_S(z) = f_\phi(z) = \frac{2}{\pi(1+z^2)},\quad
 f_{D_\ell}(z) = \frac{2z^{-2\alpha_\ell-1}e^{-z^{-2}}}{\Gamma(\alpha_\ell)}
\]
for $z>0$.
We give a short convolution argument to track the logarithmic factors introduced by products of variables with the same tail exponent.

Let \(L_1,\ldots,L_d\) be independent real random variables with densities \(g_1,\ldots,g_d\).
For a fixed \(\kappa>0\), define \(w_j(t)=e^{\kappa t}g_j(t)\).
Suppose that, after relabeling, the first \(m\) functions, with \(1\le m\le d\), satisfy \(w_j(t)=c_j H(t)+u_j(t)\), where \(H(t)=\mathbf{1}_{[0,\infty)}(t)\) and \(c_j>0\).
For some \(C,b>0\), assume that \(|u_j(t)|\le C e^{-b|t|}\) for \(j\le m\) and \(|w_j(t)|\le C e^{-b|t|}\) for \(m<j\le d\).
The density \(g\) of \(\sum_{j=1}^d L_j\) then satisfies, as \(t\to\infty\),
\[
 g(t)\sim
 \frac{\prod_{j=1}^m c_j}{(m-1)!}
 \left(\prod_{j=m+1}^d\mathbb{E}[e^{\kappa L_j}]\right)
 t^{m-1}e^{-\kappa t}.
\]
By independence, $g=g_1*\cdots*g_d$, where $*$ denotes convolution.
Using the identity $e^{\kappa t}=e^{\kappa(t-s)}e^{\kappa s}$
in the convolution integrals, we obtain $e^{\kappa t}g(t)=(w_1*\cdots*w_d)(t)$.
Expand this convolution using the decomposition above.
For \(k\ge1\), the convolution of \(k\) copies of \(H\) equals \(t^{k-1}/(k-1)!\) for \(t>0\) and vanishes for \(t<0\).
Convolution with an exponentially decaying function multiplies the leading coefficient by its integral, by dominated convergence after division by \(t^{k-1}\).
Finite convolutions of exponentially decaying functions still decay exponentially, possibly at a smaller rate.
Thus, the term with all \(m\) copies of \(H\) gives the displayed equivalent.
Terms with fewer copies are of smaller order, including when \(m=1\).

To study the density near the origin, consider a positive factor \(Z\) of \(R\) with density \(p_Z\).
Then \(-\log Z\) has density \(e^{-t}p_Z(e^{-t})\).
With \(\kappa=1\), the functions \(w_j\) for \(|N|,S,\phi\) tend to positive constants as \(t\to\infty\), with exponentially small remainders.
Those for the \(D_\ell\) decay faster than exponentially at this end.
As \(t\to-\infty\), all the \(w_j\) decay at least exponentially, as follows from the densities above.
Taking \(m=3\) gives \(g_{-\log R}(t)\sim C t^2 e^{-t}\).
Symmetry and a change of variables now yield
\[
 f_h(x)=\frac{g_{-\log R}(-\log|x|)}{2|x|}
 \sim \frac{C}{2}\log^2(1/|x|) \qquad (x\to0).
\]

To study the tails, we use the density of \(\log Z\), which is \(e^t p_Z(e^t)\).
The right-tail exponents of the two log half-Cauchy scales are both one, and the right-tail exponent of \(\log D_\ell\) is \(2\alpha_\ell\).
The right tail of \(\log|N|\) decays faster than exponentially.
Set
\[
 \kappa=\min\{1,2\alpha_1,\ldots,2\alpha_h\},\qquad
 m=2\,\mathbf{1}_{\{\kappa=1\}}
   +\sum_{\ell=1}^h\mathbf{1}_{\{2\alpha_\ell=\kappa\}} .
\]
The densities above satisfy the exponential remainder bounds for this \(\kappa\).
Applying the convolution calculation to \(\log R\) and dividing by \(2|x|\) gives
\[
 f_h(x)\sim C_h |x|^{-1-\kappa}(\log|x|)^{m-1}
 \qquad (|x|\to\infty),\qquad C_h>0.
\]
When all shapes exceed \(1/2\), \(\kappa=1\) and \(m=2\).
With \(\tau_h\) and \(\phi\) fixed, only \(|N|S\) remains up to a positive multiplier.
The same argument gives \(m=2\) at zero and \(m=1\) in the tails, with exponent one in both logarithmic transformations.
The conditional density therefore has a logarithmic singularity and tails of order \(|x|^{-2}\).

\subsection{Proof of Proposition~\TORImainref{stori:p:decay}{2}}
\label{app:proof-prp2}

The proof proceeds in three steps. 
We first derive the fractional moment identity under both priors. We then use the geometric decay of these moments to establish absolute summability of the coefficients and show that the infinite model is well defined. 
Finally, we derive the truncation error bound by coupling the infinite and truncated models through common latent factors and error terms.

Condition~\textup{(\TORImainref{stori:eq:S}{S})} in the main text requires a \(q\) satisfying
\[
 0<q<\min\{1,2a_1,2a_2\},\qquad
 r=\frac{\Gamma(a_2-q/2)}{\Gamma(a_2)}<1.
\]
For TORI we also take \(q<\nu\).

Write \(r(q)=\mathbb{E}[\delta_2^{-q/2}] =\Gamma(a_2-q/2)/\Gamma(a_2)\) for \(0\le q<2a_2\).
The function \(\log r(q)\) is strictly convex, vanishes at zero, and has derivative \(-\psi(a_2)/2\) at zero, where \(\psi\) is the digamma function.
Strict convexity follows from the strict form of H\"older's inequality for the nonconstant random variable \(\delta_2^{-1/2}\).
Thus, condition~\textup{(\TORImainref{stori:eq:S}{S})} is feasible exactly when \(\psi(a_2)>0\).
If \(r(q_0)<1\), then for \(0<q<q_0\), Jensen's inequality gives \(r(q)\le r(q_0)^{q/q_0}<1\).
We can therefore take \(q<\nu\) for every \(\nu>0\) under TORI, with no further restriction on \(a_1\) or \(a_2\).

For a TORI coefficient, integration against the gamma density gives
\[
 \mathbb{E}[U_a^q]=\mathbb{E}[\varphi_a^{-q/2}]
 =\left(\frac{\nu}{2}\right)^{q/2}
   \frac{\Gamma((\nu-q)/2)}{\Gamma(\nu/2)},\qquad 0<q<\nu .
\]
For a standard half-Cauchy variable \(S\), substitution of \(u=s^2\) in the moment integral gives
\[
 \mathbb{E}[S^q]=\frac{1}{\pi}\int_0^\infty
 \frac{u^{(q-1)/2}}{1+u}\,du=\sec(\pi q/2),\qquad 0<q<1 .
\]
Independence of the two scales gives \(\mathbb{E}[U_a^q]=\sec^2(\pi q/2)\) under S-TORI.
For each individual coefficient, the normal, its scale \(U_a\), and the gamma increments are independent.
Consequently, we have 
\begin{align*}
 \mathbb{E}[|\vartheta_a|^q]
 &=\mathbb{E}[|N_a|^q]\,\mathbb{E}[U_a^q]
   \prod_{\ell=1}^{h(a)}
      \frac{\Gamma(\alpha_\ell-q/2)}{\Gamma(\alpha_\ell)}
   =M_q r^{h(a)-1},\\
 M_q&=\frac{2^{q/2}\Gamma((1+q)/2)}{\sqrt{\pi}}\,
       \mathbb{E}[U_a^q]\,
       \frac{\Gamma(a_1-q/2)}{\Gamma(a_1)},
\end{align*}
where \(r=r(q)\).

Under the infinite prior, Tonelli's theorem and the moment identity above yield
\[
\mathbb{E}\left[\sum_{h\geq 1}\sum_{a\in\mathcal I_h}|\vartheta_a|^q\right]
 = M_q\sum_{h\geq 1}(p+h+1)r^{h-1}<\infty.
\]
Almost surely, the sum is finite and only finitely many terms have \(|\vartheta_a|>1\).
For the remaining terms, \(|\vartheta_a|\le |\vartheta_a|^q\).
Reflecting the upper triangle counts each off-diagonal entry at most twice, so \(\Pi_\infty(\mathcal T_\infty)=1\).

Fix \(\Theta\in\mathcal T_\infty\).
Let \((u_s)_{s\ge1}\) be the standard basis of \(\ell^2\).
Each coordinate matrix \(u_s u_t^*\) has trace norm one.
Hence the expansion \(\Omega=\sum_{s,t}\Omega_{st}u_s u_t^*\) converges in trace norm.
Moreover, \(\|\eta_h\|_{L^2}=1\) and \(\|\eta_s\eta_t\|_{L^2}\le\sqrt{3}\).
The sum of the \(L^2\) norms of the summands in each series in \eqref{stori:eq:fin} is finite.
This gives convergence in \(L^2\) and, by summability of their \(L^1\) norms and Tonelli's theorem, absolute convergence almost surely.
The argument does not require the Gaussian sequence itself to lie in \(\ell^2\).
Conditional on the factors, the observation has a nondegenerate Gaussian density bounded by \((2\pi v_y)^{-1/2}\prod_{j=1}^p(2\pi v_j)^{-1/2}\).
Integrating over the factors gives a finite, strictly positive density.
Measurability follows by taking limits of finite sums on their measurable convergence sets and defining the sums to be zero elsewhere.

To bound the truncation error,\label{stori:p:trunc} we pad the truncated arrays with zeros and write \(\Delta\Lambda=\Lambda-\Lambda^{[K]}\), \(\Delta\omega=\omega-\omega^{[K]}\), and \(\Delta\Omega=\Omega-\Omega^{[K]}\).
Put \(R_K=\sum_{h>K}\sum_{a\in\mathcal I_h}|\vartheta_a|\).
This includes mixed terms \(\Omega_{st}\) with \(s\le K<t\).
Since \(0<q<1\), subadditivity gives
\begin{equation}
 \mathbb{E}[R_K^q]\le
 M_q\sum_{h>K}(p+h+1)r^{h-1}
 =M_q r^K\left\{\frac{p+K+2}{1-r}+
                     \frac{r}{(1-r)^2}\right\}
 \le C_\rho \rho^K
 \label{stori:eq:tail}
\end{equation}
for \(r<\rho<1\), since \((K+1)(r/\rho)^K\) is bounded.
Each of \(\|\Delta\Lambda\|_F,\|\Delta\omega\|_2, \|\Delta\Omega\|_F\), and \(\sum_{h>K}|\Omega_{hh}|\) is at most \(2R_K\).

Couple the two observations using the same factors and errors.
For a symmetric absolutely summable matrix \(H\) and an absolutely summable vector \(b\), Gaussian moments give
\begin{equation}
 \mathbb{E}\left[\left(\sum_h b_h\eta_h+
     \sum_{s,t}H_{st}\eta_s\eta_t\right)^2\right]
 =\|b\|_2^2+2\|H\|_F^2+(\operatorname{tr}H)^2 .
 \label{stori:eq:gauss}
\end{equation}
For finite arrays, the cross term vanishes by symmetry, and the fourth moments give the three Gaussian pairings.
The infinite identity follows by the \(L^2\) convergence above and absolute convergence of the diagonal sum.
The expected squared distance in this coupling therefore gives
\[
 W_2^2(P_\Theta,P_{\Theta^{[K]}})
 \le \|\Delta\Lambda\|_F^2+\|\Delta\omega\|_2^2+
     2\|\Delta\Omega\|_F^2+
     (\operatorname{tr}\Delta\Omega)^2
 \le 20R_K^2 .
\]
The trace term controls the change in the mean of the quadratic form.
Markov's inequality and \eqref{stori:eq:tail} prove the claimed probability bound, with a change in \(C_\rho\).
The same argument bounds the probability that any of the four coefficient errors above exceeds \(\epsilon\).

\subsection{Proof of Theorem~\TORImainref{stori:t:weak}{1}}
\label{app:proof-thm1}

The proof consists of two parts. We first establish Kullback--Leibler support at the true distribution and apply Schwartz's theorem to obtain weak posterior consistency for the joint distribution of $(X,Y)$. We then exploit the Gaussian quadratic structure of the model to show that weak convergence implies convergence of the moments that determine the regression coefficients. This allows us to establish posterior consistency for both the regression coefficients and the regression function without requiring identifiability of the latent representation.

Let \(P_\Theta\) be the law of \((X,Y)\) after integrating out the factors.
Suppose \(Z_i=(X_i,Y_i)\) are independent draws from \(P_0=P_{\Theta_0}\), where \(\Theta_0\in\mathcal T_J\).
Let \(\Pi_J\) be either prior, fixed independently of the data and sample size.
We impose condition~\textup{(\TORImainref{stori:eq:S}{S})} when \(J=\infty\).
For fixed \(J=K\), all positive hyperparameters are allowed.
To prove Theorem~\TORImainref{stori:t:weak}{1}, we first show that for every \(\epsilon>0\),
\[
 \Pi_J\{\Theta:\operatorname{KL}(P_0\Vert P_\Theta)
                   <\epsilon\}>0 .
\]

We first show that every neighborhood of the true parameter has positive prior mass.
To this end, we condition on the sigma-field \(\mathcal G\) generated by all gamma increments under TORI, and by all gamma increments and block-specific global scales under S-TORI.
Given \(\mathcal G\), the free coefficients are independent.
Each has full support on \(\mathbb R\), since its conditional law is a mixture of normals with strictly positive variances.
The independent noise variances have positive densities on \((0,\infty)\).
Thus every open rectangle in finitely many free coefficients and variances has positive conditional probability almost surely, provided its variance intervals lie in \((0,\infty)\).
For fixed \(K\), this proves positive mass for every \(d\)-ball without any moment condition.

For \(J=\infty\), fix \(\xi>0\) and \(\Theta_0\in\mathcal T_\infty\).
Define
\[
 A_H=\{d(\Theta,\Theta^{[H]})<\xi/3\},\qquad
 C_H=\{d(\Theta^{[H]},\Theta_0^{[H]})<\xi/3\}.
\]
By absolute summability, \(\Pr(A_H)\to1\) and \(d(\Theta_0,\Theta_0^{[H]})\to0\).
Choose a deterministic \(H\) for which \(\Pr(A_H)>0\) and the latter distance is less than \(\xi/3\).
The event \(C_H\) contains a finite open rectangle, so \(b_H=\Pr(C_H\mid\mathcal G)>0\) almost surely.
Given \(\mathcal G\), \(A_H\) and \(C_H\) are independent.
The event \(A_H\) involves only levels above \(H\), whereas \(C_H\) involves only retained coefficients and variances.
Hence
\[
 \Pi_\infty\{d(\Theta,\Theta_0)<\xi\}
 \ge\Pr(A_H\cap C_H)
 =\mathbb{E}[\mathbf{1}_{A_H}b_H]>0 .
\]
Conditioning here is essential because the two sets of coefficients share random scales.

We now relate these parameter neighborhoods to Kullback--Leibler neighborhoods of the observed law.
Let \(\widetilde P_\Theta\) denote the joint law of the factors and the observation.
The factor law is the same for all parameters.
The chain rule for relative entropy therefore reduces the complete-data divergence to the expected conditional Gaussian divergence.
Put \(D\Lambda=\Lambda-\Lambda_0\), \(D\omega=\omega-\omega_0\), \(D\Omega=\Omega-\Omega_0\), and \(a(u,v)=\log(v/u)+u/v-1\).
By \eqref{stori:eq:gauss},
\begin{align*}
 2\operatorname{KL}(\widetilde P_{\Theta_0}
                 \Vert\widetilde P_\Theta)
 &=\sum_{j=1}^p\left\{a(v_{0j},v_j)
           +\frac{\|(D\Lambda)_{j\cdot}\|_2^2}{v_j}\right\}
           +a(v_{0y},v_y)\\
 &\quad+\frac{\|D\omega\|_2^2+2\|D\Omega\|_F^2+
                  (\operatorname{tr}D\Omega)^2}{v_y}.
\end{align*}
As \(d(\Theta,\Theta_0)\to0\), all variances converge to positive limits, the displayed coefficient norms vanish, and \(|\operatorname{tr}(D\Omega)|\le\sum_h|D\Omega_{hh}|\to0\).
Marginalization cannot increase relative entropy.
Hence every observed Kullback--Leibler neighborhood contains a \(d\)-ball of positive prior mass.

Having established the Kullback--Leibler support condition, we apply
the weak consistency theorem of \citet{schwartz1965bayes} to obtain
\[
 \Pi_J(P_\Theta\notin U\mid Z_{1:n})\rightarrow 0
 \qquad P_0^\infty\text{-almost surely}
\]
for every weakly open neighborhood \(U\) of \(P_0\).

We next derive the conditional mean of the response given the predictors.\label{stori:c:function} Write \(\Sigma=\Lambda\Lambda^*+\Psi\), \(A=\Lambda^*\Sigma^{-1}\), and \(V=I-A\Lambda\).
The matrix \(\Sigma\) is positive definite because \(\Psi>0\).
Every finite subvector of the factors is jointly Gaussian with \(X\), by \(L^2\) approximation.
Its conditional mean and covariance given \(X=x\) are the corresponding coordinates and submatrix of \(Ax\) and \(V\), respectively.
Apply these formulas to the response truncated at level \(H\), conditioning on the full \(X\).
The truncated responses converge in \(L^2\), so their conditional means converge in \(L^2\) as well.
The leading blocks of \(\Omega\), padded by zeros, converge in trace norm.
The operator \(V\) is bounded, and the truncated linear coefficients converge in \(\ell^2\).
Thus a version of the conditional mean is $m_\Theta(x)=\alpha+x^\top\beta+x^\top Qx$, where $\alpha=\operatorname{tr}(\Omega V)$, $\beta=A^*\omega$ and $Q=A^*\Omega A$.
In finite dimensions, the expression follows directly from Gaussian conditioning.
In particular, the coefficient of \(x_jx_\ell\) is \(2Q_{j\ell}\) for \(j<\ell\), while the coefficient of \(x_j^2\) is \(Q_{jj}\).

Suppose \(P_{\Theta_k}\) converges weakly to \(P_0\).
We now show that the moments used to recover the regression coefficients also converge.
First, there is an absolute constant \(C\) such that \(\mathbb{E}_\Theta[Y^4]\le C(\mathbb{E}_\Theta[Y^2])^2\) throughout the model.
For a finite response polynomial, diagonalize its symmetric quadratic matrix by an orthogonal transformation.
After centering, the response is a sum of independent terms of the form \(W=aZ+b(Z^2-1)\) with \(Z\) standard normal.
The independent Gaussian noise term corresponds to \(b=0\).
Direct calculation gives
\[
 \mathbb{E}[W^4]=3a^4+60a^2b^2+60b^4
 \le15(a^2+2b^2)^2=15(\mathbb{E}[W^2])^2.
\]
Expanding the fourth moment of the independent centered sum preserves the bound with constant \(15\).
Restoring the mean and using \((s+t)^4\le8(s^4+t^4)\) gives \(C=120\).
The same bound holds in the infinite model by almost sure and \(L^2\) convergence of the response truncations and Fatou's lemma.

Write \(\mathbb{E}_k[\cdot]\) and \(P_k\) for expectation and probability under \(P_{\Theta_k}\).
Tightness of the response marginals allows us to choose \(M\) such that \(\sup_k P_k(|Y|>M)<1/(4C)\).
Cauchy--Schwarz now gives
\[
 \mathbb{E}_k[Y^2]\le M^2+(\mathbb{E}_k[Y^4])^{1/2}P_k(|Y|>M)^{1/2}
 \le M^2+\frac12 \mathbb{E}_k[Y^2].
\]
Thus \(\sup_k \mathbb{E}_k[Y^4]<\infty\).
The centered Gaussian predictor laws also converge weakly.
Their characteristic functions give convergence of \(u^\top\Sigma_k u\) for each \(u\), hence \(\Sigma_k\to\Sigma_0\) by polarization.
In particular, \(\sup_k \mathbb{E}_k[\|X\|^8]<\infty\).
Cauchy--Schwarz gives uniformly bounded second moments of \(Y\), \(XY\), and \(YXX^\top\), entrywise.
Uniform integrability and weak convergence therefore imply convergence of all their expectations.

To recover the regression coefficients from these moments, let \(\mu=\mathbb{E}_\Theta[Y]\), \(u=\mathbb{E}_\Theta[XY]\), and \(H=\mathbb{E}_\Theta[YXX^\top]\).
Conditioning on \(X\) and using centered Gaussian moments, we obtain $\mu=\alpha+\operatorname{tr}(Q\Sigma)$, $u=\Sigma\beta$ and $H=\mu\Sigma+2\Sigma Q\Sigma$, where the last identity follows by expanding \(\mathbb{E}[X_jX_kX_sX_t]\) as the sum of three covariance products.
Since \(\Sigma_0\) is positive definite, $Q=2^{-1}\Sigma^{-1}(H-\mu\Sigma)\Sigma^{-1}$, $\beta=\Sigma^{-1}u$ and $\alpha=\mu-\operatorname{tr}(Q\Sigma)$ are continuous at the true moments.
Consequently, weak convergence within the model implies convergence of \((\alpha,\beta,Q)\).
Moreover, with \(X\sim P_{0,X}\), we have 
\begin{align*}
 \|m_\Theta-m_{\Theta_0}\|_{L^2(P_{0,X})}
 &\le |\alpha-\alpha_0|+\|\beta-\beta_0\|_2
             (\mathbb{E}_0[\|X\|^2])^{1/2}\\
 &\quad+\|Q-Q_0\|_F(\mathbb{E}_0[\|X\|^4])^{1/2}.
\end{align*}
Both predictor moments are finite.
Metrizability of the weak topology turns the sequential continuity just proved into continuity relative to the model.
The inverse image of each stated neighborhood therefore contains the intersection of the model with a weak neighborhood of \(P_0\).
Weak posterior consistency proves both regression assertions.
This argument identifies functions of the observed law even when distinct latent representations give the same law.

% S2. Posterior computation and the effective factor dimension
\section{Posterior computation and effective factor dimension}
\label{app:tori:computation}

\subsection{Data augmentation and the MALA update}
\label{app:tori:sampler}

We provide additional details on data augmentation and the MALA update (Step~3) for the Metropolis-within-Gibbs sampler described in Section~\TORImainref{subsec:computation}{2.5} of the main text.
Let $\lambda_j^\top$ denote the $j$th row of $\Lambda$ and define $\mu(u)=u^\top\omega+u^\top\Omega u$.
For an observed continuous variable, copy its value into the corresponding entry of $X^*$ or $Y^*$.
For an ordinal predictor or response in category $c$, draw from
\[
X_{ij}^*\mid -
\sim N(\lambda_j^\top\eta_i,\sigma_{x,j}^2),
\qquad
Y_i^*\mid -
\sim N(\mu(\eta_i),\sigma_y^2),
\]
respectively, truncating the normal distribution to
the interval between the two known thresholds for category $c$ of the corresponding variable.
Under ignorable missingness, draw each missing entry from the corresponding untruncated normal distribution.

For the latent factor update, let $X_i^*$ denote the augmented predictor vector for observation $i$, and define $r_i(u)=X_i^*-\Lambda u$ and $s_i(u)=Y_i^*-\mu(u)$.
Up to an additive constant, the log full conditional density of $\eta_i$ and its gradient are given by
\begin{align*}
L_i(u)
&=-\frac{1}{2}u^\top u
-\frac{1}{2}r_i(u)^\top\Psi^{-1}r_i(u)
-\frac{s_i(u)^2}{2\sigma_y^2},\\
\nabla L_i(u)
&=-u+\Lambda^\top\Psi^{-1}r_i(u)
+\frac{s_i(u)}{\sigma_y^2}(\omega+2\Omega u).
\end{align*}

For a step size $\epsilon>0$, let $q_i(u'\mid u)$
denote the Gaussian proposal density with mean
$u+\epsilon^2\nabla L_i(u)/2$ and covariance
$\epsilon^2 I_K$.
Given the current value $u=\eta_i$, accept the
proposed value $u'$ with probability
\[
\min\left\{
1,\
\exp\{L_i(u')-L_i(u)\}
\frac{q_i(u\mid u')}{q_i(u'\mid u)}
\right\}.
\]
Otherwise, retain the current value $u$.
Conditional independence across observations allows
these proposals to be computed in parallel, with a
separate acceptance decision for each observation.

\subsection{Auxiliary variable updates for S-TORI}
\label{app:tori:iteration}

We provide the full conditional distributions for the shrinkage parameters of S-TORI in Step~4 of the sampler described in
Section~\TORImainref{subsec:computation}{2.5} of the main text.
We use the parametrization under which the density of $\operatorname{IG}(a,b)$ is proportional to
$x^{-a-1}\exp(-b/x)$ for $x>0$.
Following \citet{makalic2016simple}, we represent each standard half-Cauchy scale parameter $T$ through the hierarchical specification
\[
T^2\mid\zeta
\sim\operatorname{IG}\left(
\frac{1}{2},\frac{1}{\zeta}
\right),
\qquad
\zeta\sim\operatorname{IG}\left(
\frac{1}{2},1
\right).
\]
Denote the auxiliary variables associated with
$S_a$ and $\phi_b$ by $\xi_a$ and $\chi_b$,
respectively.

For each coefficient $\vartheta_a$ belonging to
block $b=b(a)$, update the squared local scale
and its auxiliary variable from
\begin{align*}
S_a^2\mid -
\sim\operatorname{IG}\left(
1,\
\frac{1}{\xi_a}
+\frac{\tau_{h(a)}\vartheta_a^2}{2\phi_b^2}
\right),\qquad
\xi_a\mid -
\sim\operatorname{IG}\left(
1,\
1+\frac{1}{S_a^2}
\right).
\end{align*}
Let $\mathcal B_b=\{a:b(a)=b\}$ and
$H_b=|\mathcal B_b|$, so that
$H_\lambda=pK$, $H_\omega=K$, and
$H_\Omega=K(K+1)/2$.
For each block $b\in\{\lambda,\omega,\Omega\}$,
update the squared global scale and its auxiliary
variable from
\begin{align*}
\phi_b^2\mid -
\sim\operatorname{IG}\left(
\frac{H_b+1}{2},\
\frac{1}{\chi_b}
+\frac{1}{2}
\sum_{a\in\mathcal B_b}
\frac{\tau_{h(a)}\vartheta_a^2}{S_a^2}
\right),\qquad
\chi_b\mid -
\sim\operatorname{IG}\left(
1,\
1+\frac{1}{\phi_b^2}
\right).
\end{align*}

\subsection{Prediction of new observations}
\label{app:tori:prediction}

For a fully observed continuous predictor vector \(x\), we average over posterior draws \(\Theta^{(m)}\) from the training data, keeping their weights fixed when \(x\) is supplied.
By \eqref{eq:induced_regression} in the main text, the point prediction is
\[
 \widehat y(x)=\frac{1}{M}\sum_{m=1}^M
 \left\{\operatorname{tr}(\Omega^{(m)} V^{(m)})
   +(\omega^{(m)})^\top u_m
   +u_m^\top\Omega^{(m)}u_m\right\},
 \qquad u_m=A^{(m)}x.
\]
For a predictive interval, draw \(\eta_*^{(m)}\) from \(N_K(u_m,V^{(m)})\) and then draw \(y_*^{(m)}\) from the response model at \(\eta_*^{(m)}\) and \(\Theta^{(m)}\), including the Gaussian error of variance
\((\sigma_y^2)^{(m)}\).
Empirical quantiles of these draws give the interval endpoints.
All \(K\) factors enter both calculations.

\subsection{The joint Gram projection criterion}
\label{app:tori:gram}

At a fixed draw, define the trace-normalized joint Gram matrix
\[
 G_{\mathrm{joint}}=
   \frac{\Lambda^*\Lambda}{\|\Lambda\|_F^2}
  +\frac{\omega\omega^*}{\|\omega\|_2^2}
  +\frac{\Omega^*\Omega}{\|\Omega\|_F^2},
\]
with each zero block contributing zero.
For any orthogonal projection \(P\) of rank \(r\), cyclicity of the trace gives
\[
 \operatorname{tr}(P G_{\mathrm{joint}})
   =\frac{\|\Lambda P\|_F^2}{\|\Lambda\|_F^2}
    +\frac{\|P\omega\|_2^2}{\|\omega\|_2^2}
    +\frac{\|\Omega P\|_F^2}{\|\Omega\|_F^2}.
\]
Thus each nonzero block contributes the fraction of its squared norm captured by the projected directions.

Let \(\rho_1\ge\rho_2\ge\cdots\ge0\) be the eigenvalues of \(G_{\mathrm{joint}}\), with corresponding orthonormal eigenvectors \(e_j\).
For \(d_j=\|Pe_j\|_2^2\), we have \(0\le d_j\le1\), \(\sum_jd_j\le r\), and \(\operatorname{tr}(P G_{\mathrm{joint}})=\sum_j\rho_jd_j\).
Padding with zero eigenvalues when needed, for \(r\ge1\) we obtain
\[
 \sum_{j=1}^r\rho_j-\operatorname{tr}(P G_{\mathrm{joint}})
 \ge \rho_r\left\{\sum_{j=1}^r(1-d_j)-\sum_{j>r}d_j\right\}
 \ge0 .
\]
The projection onto the first \(r\) eigenvectors attains equality.
The case \(r=0\) is immediate.
The same proof applies with fixed nonnegative weights on the three normalized blocks.

For \(M\) draws, let \(\bar\rho_j=M^{-1}\sum_{m=1}^M\rho_j^{(m)}\), where the eigenvalues are sorted within each draw.
When \(\sum_{j=1}^K\bar\rho_j>0\), the diagnostic in the main text is
\[
 K_{\mathrm{eff}}(c)=\min\left\{r\in\{1,\ldots,K\}:
 \frac{\sum_{j=1}^r\bar\rho_j}{\sum_{j=1}^K\bar\rho_j}\ge c
 \right\},\qquad c=0.90.
\]
The numerator averages the maximum captured trace over draws.
The maximizing subspace may vary from one draw to the next.

Under the simultaneous transformation \((\Lambda,\omega,\Omega)\mapsto(\Lambda U,U^*\omega,U^*\Omega U)\) with \(U\) orthogonal, each normalized block transforms by conjugation.
Hence \(G_{\mathrm{joint}}\mapsto U^*G_{\mathrm{joint}}U\), which preserves the eigenvalues and \(K_{\mathrm{eff}}(c)\).
In the infinite model the projection argument holds for the positive trace-class operator on \(\ell^2\).
Entrywise absolute summability depends on the basis.
For instance, an orthogonal map can send the first basis vector to a unit vector proportional to \((1/h)_{h\ge1}\), which belongs to \(\ell^2\) but lies outside \(\ell^1\).

% End of supplementary material.

\endgroup
\end{document}